\documentclass[11 pt, a4paper]{article}

\usepackage{graphicx} % Required for inserting images
\usepackage[utf8]{inputenc}
\usepackage[T1]{fontenc}
\usepackage{lmodern}
\usepackage{geometry}
\usepackage{amsmath} 
\allowdisplaybreaks
\usepackage{amsthm}
\usepackage{amssymb}
\usepackage{float}
\usepackage{color}
\usepackage[english]{babel}
\usepackage[ruled,vlined]{algorithm2e}
\usepackage{multirow}
\usepackage{setspace}
\usepackage{longtable}
\usepackage{caption}
\usepackage{subcaption}
\usepackage{tikz}
\usepackage{emptypage}
\usepackage{bm}
\usepackage{hhline}
\usepackage{diagbox}
\usepackage[colorlinks, citecolor=blue]{hyperref}
\usepackage[authoryear, round]{natbib}
\usepackage{authblk}
\usepackage{booktabs}
\usepackage{lineno}
\usepackage{csquotes}
\usepackage{graphicx} % Required for inserting images
\usepackage{natbib}
\usepackage{xr} 
\usepackage{enumitem}

\author[1,2]{Andr\'e Lu\'is Luza}
\author[1,3]{Didier Alard}
\author[4]{Fr\'ed\'eric Archaux}
\author[2]{Fr\'ed\'eric Barraquand}

\affil[1]{UMR Biodiversité Gènes et Communautés, University of Bordeaux,  INRAE, Pessac, France}
\affil[2]{Institute of Mathematics of Bordeaux, University of Bordeaux, CNRS, Bordeaux INP, Talence, France}
\affil[3]{US Fauna, University of Bordeaux, Pessac, France}
\affil[4]{UR EFNO - Ecosystèmes forestiers, INRAE, Nogent sur Vernisson, France}

\date{}%empty date

\title{A two-decade analysis of butterfly occupancy trends in southwestern France reveals more declines than increases}
\begin{document}

\maketitle

\begin{abstract}
Tracking species trends at national or regional level allows to pilot local conservation policy. However, precise information at regional scale is often lacking when the desired spatial grid is fine-scaled and standardized surveys are sparse: one solution involves pooling diverse available datasets using appropriate models. Using multi-season site-occupancy models, we estimated annual occupancy of 104 species of butterflies over 20 years (2005–2024) by combining opportunistic and standardized data from southwestern France. Because data quantity increased over time, we ran simulations to evaluate which model out of several state-of-the-art options robustly separated true occupancy from data-quantity trends. We then compared estimated occupancy, naïve occupancy, and abundance trends, and evaluated estimated area of occupancy against red list thresholds. In simulations, occupancy models with temporal autocorrelation and year random effects yielded unbiased occupancy estimates and fair uncertainty estimates when data were scarce, in spite of increases in data quantity over time. In empirical analyses, 65 out of the 104 evaluated species (62.5\%) showed an occupancy decrease, in line with trends in other countries. The occupancy-abundance correlation was positive for 72\% of the species, and strongly so ($\geq 0.25$) for 17 species. Estimated occupancy area was always larger than red list thresholds, indicating that current distributions may be wider than previously documented. Eight out of 28 Data Deficient and Near-Threatened species showed higher decline probability than threatened species, and occupancy decline exceeding 30\%, and may therefore become locally threatened in the coming decades. 
\end{abstract} %250 words. Should be max 250


\noindent  {\small  $^*$ Correspondence to \texttt{luza.andre@gmail.com}, \texttt{frederic.barraquand@u-bordeaux.fr}}

%\textbf{Short summary}
%Evaluating species occupancy under imperfect detection is key for assessing properly population status and characterizing species trends. We studied butterfly occupancy over two decades in Nouvelle-Aquitaine, SW France. Among the 104 evaluated species, a majority of 62.5\% had lower occupancy in 2024 than in 2005. We observed that decline probabilities and the area of occupancy do not always correspond to red list status and area thresholds, which opens up opportunities for improvements in threat assessments through occupancy modeling.

\thispagestyle{empty}

\newpage
\doublespacing

%\linenumbers %to add for manuscript submission, to remove for preprinting

\section{Introduction}

Evaluating national and regional trends in species occupancy area is fundamental for assessing population status and proposing management and conservation actions. The assessment of species population status depends on the existence of robust information about population parameters such as extinction probability, population size, area of occupancy and extent of species occurrence \citep{zulian2021integrating, finn2023more, anderson2023integrating, lewthwaite2026multi}, which form the basis for the formulation of red lists of threatened species \citep{natural2024iucn}. However, obtaining information about population status in space and time is challenging for extremely diverse taxa such as invertebrates, mostly due to the limited availability of data and scarce information on the baseline state of populations \citep{didham2020interpreting, warren2021decline, lewthwaite2026multi, riva2026addressing}.

Under the current pace of land use change, agriculture intensification and alterations in the climate, many groups of significant ecosystem importance are experiencing dramatic and rapid declines, among them butterflies \citep{warren2021decline, engelhardt2022consistent, edwards2025rapid, leuenberger2025three, riva2026addressing} and other pollinating insects \citep{dennis2019trends, powney2019widespread}. Pooling together data from non-structured, semi-structured and structured data offer new opportunities to expand inference on threats and fill spatial and temporal gaps in biodiversity data of those groups, especially when structured and well-delineated long-term biodiversity monitoring schemes are not available or cover small spatial extents \citep{altwegg2019occupancy, kelling2019semistructured, rapacciuolo2021deriving, lewthwaite2026multi}. However, quantifying population trends from these pooled datasets is far from trivial, since the quantity and availability of biodiversity records is unequal over space, time, and data types \citep{rapacciuolo2021deriving}. For example, whatever the taxonomic group, the quantity of data is far greater today than in the past and is concentrated in the vicinity of large cities and accessible areas \citep{dennis2017efficient, altwegg2019occupancy, rapacciuolo2021deriving, guery2026identifying}. Opportunistic data (either non-structured or semi-structured) are also much more abundant and readily available than structured survey data \citep{kelling2019semistructured}, which cause spatial and temporal heterogeneity in survey effort and species' recording frequency \citep{isaac2015bias, rapacciuolo2021deriving}. The heterogeneity in data quantity and the bias in opportunistic biodiversity records are key aspects that models must handle to fill gaps with meaningful information about population trends \citep{bowler2024treating}. 

In the last decade, researchers have increasingly used occupancy models to analyse combined data from structured surveys, citizen science projects, and opportunistic wildlife sightings \citep{isaac2015bias, kelling2019semistructured, altwegg2019occupancy}. Occupancy models are supposed to provide annual occupancy estimates both corrected for imperfect detection and temporal variation in sampling effort (data quantity). This is achieved by the explicit modeling of sampling effort variables and false negatives -- non-detections of a focal species in truly occupied sites -- \citep{mackenzie2003estimating}, thus avoiding the artificial impression of thriving populations when what is increasing over time is the quantity of data and detection probability \citep{kery2010site, vanstrien2013occupancy, vanstrien2013opportunistic}. The approach appears robust and able to account for spatial and temporal autocorrelation  \citep{diana2023fast, doser2024fractional} and heterogeneity in occupancy data \citep{vonhirschheydt2023mixed, hochachka2023considerations, luza2026evaluating}, and has recently been incorporated into routines for producing annual indicators of population status \citep{outhwaite2019annual, boyd2023operational, vimont2025routine}. Although the heterogeneity produced by pooled datasets does not preclude the estimation of annual occupancy using occupancy models \citep{outhwaite2018prior, outhwaite2019annual, doser2024fractional}, recent evaluations show that such models, often including spatially and temporally autocorrelated random effects, can be difficult to estimate properly at large spatial scales where data can be scarce \citep{luza2026evaluating}. Some questions therefore remain as to what occupancy model structures can be used to construct routinely regional or national indicators. 

Although many datasets exhibit temporal trends in data volume \citep{isaac2014statistics, altwegg2019occupancy, rapacciuolo2021deriving}, few studies use simulations to evaluate how statistical models handle them. Notable exceptions include \cite{kery2010site} and \cite{isaac2014statistics}. \cite{kery2010site} simulated temporal increases in missing values (from 0\% to 50\%) due to unsurveyed sites and/or unrecorded surveys or species, finding that these gaps minimally affected occupancy estimations. Meanwhile, \cite{isaac2014statistics} simulated data with varying recording intensities and temporal biases to evaluate 11 trend estimation methods. They demonstrated that simpler models are highly vulnerable to fluctuating data volumes, imperfect detection, uneven sampling effort and spatial biases, which often lead to inflated Type I errors. In contrast, multi-season occupancy models proved much more robust and powerful. However, these existing simulations have not kept pace with recent multi-site occupancy models that incorporate spatially and temporally structured random effects to correct for biases and heterogeneity in biodiversity records \citep{outhwaite2018prior, hepler2021spatiotemporal, doser2024fractional, dennis2025efficient, fajgenblat2025backcasting}. 

The first objective of this study was to use simulations to evaluate which of three candidate multi-season site-occupancy models produces the most accurate and precise annual occupancy estimates and other model parameters (coefficients, autocorrelation terms) when subjected to different temporal autocorrelation scenarios and sampling designs that generate realistic heterogeneous occupancy data. Then, based on the best-performing model, we estimated the occupancy of 104 butterflies over 20 years in Nouvelle-Aquitaine, SW France, a region with a large number of butterfly species \citep{gourvil2022atlas} and that has experienced significant changes in land use and climate over the past few decades \citep{andriamanantena2022climate}. We then compared estimated occupancy trends with naïve trends (uncorrected for detection), and with abundance trends estimated with standardized counts. Finally we compared decline probabilities and the estimated area of occupancy (AOO) against the current red list thresholds, to understand if the estimated AOO matched the IUCN AOO for defining the threat level, and if some species could qualify for higher threat level due to their steep occupancy declines.

\newpage

\section{Material and Methods}

\subsection{Butterfly data}

These were collected in Nouvelle-Aquitaine, which is the largest region of metropolitan France ($84,000~\text{km}^2$, 12.5\% of the territory). The region was established in 2016 through the merger of three former administrative regions: Aquitaine, Poitou-Charentes, and Limousin. This history contributed to shaping the spatial variation and uneven availability of biodiversity data in Nouvelle-Aquitaine \citep{guery2026identifying}. The region is further divided in twelve departments, which exhibit sharp economic and environmental contrasts, ranging from the highest urban density and industrial activity in Gironde, to agricultural and tourist-reliant rural areas in Dordogne, and a diverse industrial and coastal economy in Pyrénées-Atlantiques.

Opportunistic and standardized survey data have been compiled by the Nouvelle-Aquitaine Wildlife Observatory (`Observatoire de la faune sauvage de Nouvelle-Aquitaine', FAUNA, \url{https://observatoire-fauna.fr/}). Opportunistic data sources consist of both citizen science data and surveys of specific areas (e.g., a natural reserve, a golf course) that do not follow a presence/absence or rigorous transect protocol, but can be made by skilled naturalists. Standardized data were generally collected using Pollard Walk transects (5m. wide, 10 or more minutes, 100+ m of length) in programs like STERF (French acronym for \textit{Suivi Temporel des Rhopalocères de France}, which is part of the European Butterfly Monitoring Program) and natural parks' monitoring. However, opportunistic and standardized data could not always be separated from each other due to insufficient metadata over the whole region (though such metadata was richer than in national and international data repositories). Records were therefore aggregated and analysed with occupancy models in this study. This assumes that non-structured data carry the same weight as structured data \citep{fletcherjr2019practical}. Although this assumption is hardly met in practice \citep{isaac2015bias, kelling2019semistructured, johnston2020estimating}, fitting occupancy models to a combination of datasets has shown promising results, and comprises the most reasonable strategy for modeling species distribution when dataset types cannot be distinguished. Conversely, integrated distribution models are preferable when data types can be safely differentiated \citep{fletcherjr2019practical}.

\begin{figure}[htbp]
    \centering
    \includegraphics[width=1\linewidth]{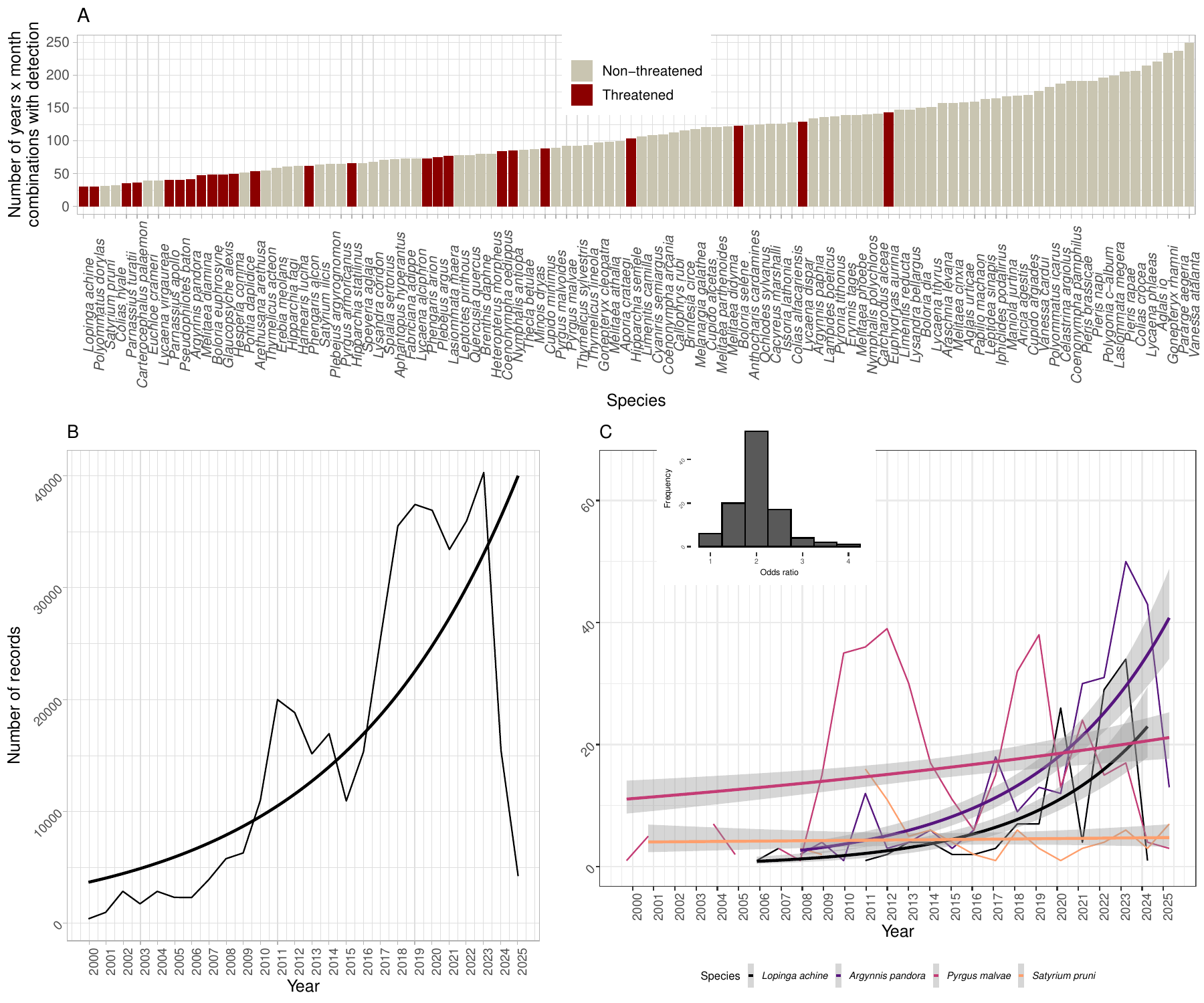}
    \caption{Species included in occupancy analyses (A), total number of butterfly records in FAUNA data base from 2000 to 2025 (B), the number of records of four selected species over time (C) and the effect of year on the number of records (histogram inset in C). In A, threatened species are shown as red bars. %IUCN criteria were used to create red lists in the former regions of Aquitaine and Poitou-Charentes. Limousin has its own classification scheme. Species threatened in any former administrative region (red) were those labeled as "CR", "EN", "VU", "RE" (IUCN status), "Vulnérable(horsCausse)" (Limousin status). Non-threatened species were those labeled as "NT", "LC", "DD", "NA(a)" (meaning introduced species), "NA(b)" (meaning species with marginal or sporadic occurrence) (IUCN status), "indetermine", "Rare", "Rare(horsCausse)" (Limousin status). %this is not needed I think and the leend was too long. 
    Data upload and curation are always ongoing, causing the drop in the number of records in 2025 seen in B and C. The relationship between number of records per species and year was estimated from a Poisson GLM with the number of records as response variable and species, scaled year and their interaction as predictors. The incidence rate ratio values deriving from this model are shown in the inset histogram, whose y-axis indicates the number of species per incidence rate value. Note in C that all incidence rate ratios were higher than 1, showing that there were increases in the number of records over the years for all species. The four displayed species in C were those showing the most extreme incidence rate ratios: the two species closest to 1, and the two species farthest from 1. %Data from the Nouvelle-Aquitaine Wildlife Observatory (FAUNA, \url{https://observatoire-fauna.fr/}).
    }
    \label{fig:butterfly-data}
\end{figure}

Our dataset included $n=395,547$ observations of 104 butterfly species (Lepidoptera) obtained from 2005 to 2024 in 21,838 1$\times$1 km$^2$ cells, corresponding to 24.2\% of the 90,290 cells of the Nouvelle-Aquitaine systematic grid. The datasets were downloaded on 2025-11-12 directly from the FAUNA website. % (under a special license for accessing fine-resolution and sensitive species data).
As data were very sparse before 2005 and in 2025 (Fig. \ref{fig:butterfly-data}), we restricted the analysis to 2005-2024. The analysed species were detected in at least three different years, and had at least 30 detections and non-detections over the period of study. We established occupancy data of a focal species using community-level butterfly data. The presence of any butterfly species confirmed that a site was surveyed: the focal species was treated as detected when present on a site's checklist and undetected when absent \citep{kery2010site, vanstrien2013opportunistic}. The most recorded species were the red admiral \textit{Vanessa atalanta}, the speckled wood \textit{Pararge aegeria}, and the common brimstone \textit{Gonepteryx rhamni} (Fig. \ref{fig:butterfly-data}A). 

As Nouvelle-Aquitaine is a new region and still lacks a red list of threatened species, we compiled data on threat status from the pre-existing red lists of former administrative regions of Aquitaine \citep{oafs2019liste}, Poitou-Charentes \citep{Poitou2019liste} and Limousin \citep{Delmas2000liste}. The Aquitaine assessment covers the period from 2008 to 2017, and the Poitou-Charentes assessment covers the period from 2003 to 2014. Both were based on IUCN criteria to determination of species status. For Limousin, the evaluation compared data from older historical lists with modern standardized surveys (early 2000s), with species being classified as e.g. \textit{Rare}, \textit{Undetermined}, or \textit{Vulnérable}. In our compilation, we adopted a cautious approach to status determination, whereby species listed in more than one former region were assigned the highest threat level, due to uncertainties. For example, \textit{Boloria selene} -- classified as Vulnerable in Poitou-Charentes, Near-Threatened in Aquitaine, and unlisted or of unknown status in Limousin -- was considered `Vulnerable' at the regional level. The comparison of our list of 104 species with the compilation of red lists showed that 24 of the 104 species are threatened with regional extinction in one or two lists, and 28 are Data Deficient, Near-Threatened, or indeterminate (Limousin list) (Fig. \ref{fig:butterfly-data}A). A total of 29 species included in the red lists did not appear in our list of 104 studied species.

The detection history of each butterfly species $y_{itj}$ consisted of the binary detection and non-detection data obtained from each cell $i$, year $t$ and month $j$. Exploratory analyses of detection histories revealed a mixed-design data, with a predominance of sites with zero to one butterfly observation, while temporally replicated surveys were available only for a few cells corresponding to monitoring sites (natural parks, study sites located in Bordeaux M\'etropole). Furthermore, the total and per-species number of records steeply increased over time, challenging a straightforward understanding of annual occupancy from the raw data (Fig. \ref{fig:butterfly-data}B,C). Such data heterogeneity makes it necessary to evaluate the robustness of occupancy models accounting for spatial and temporal autocorrelation to variation in data quantity over time. Although in theory occupancy models should work well in this situation, simulations were done for older occupancy models but not for recent state-of-the-art occupancy models incorporating spatial and temporal autocorrelation, which can be more challenging to fit precisely due to the inclusion of structured random effects \citep{luza2026evaluating}.

\subsection{Simulations and model evaluation}

\subsubsection{Candidate models}

Three candidate multi-season single-species site occupancy models (MSOMs) were evaluated (Table \ref{tab1}): \texttt{stPGocc} - occupancy model with an exponential model of spatial autocorrelation and AR(1) model of temporal autocorrelation \citep{doser2022spOccupancy}; \texttt{tPGocc} - model with AR(1) temporal autocorrelation alone \citep{doser2022spOccupancy}; \texttt{RW} - model with random walk temporal autocorrelation alone \citep{outhwaite2018prior}.

MSOMs consist of two submodels. The first submodel deals with the latent and binary species occupancy state $z_{it}$ at $i=1, ..., I$ sites and along $t=1, ..., T$ primary occasions/years \citep{mackenzie2003estimating, doser2022spOccupancy}. The state $z_{it}$ is drawn from a Bernoulli distribution depending on the probability of site occupancy in a given primary occasion $\psi_{it}$ (Table \ref{tab1}). Occupancy of a site is assumed to be constant within a primary occasion (closure assumption), which allows for the separate estimation of occupancy and detection probabilities \citep{mackenzie2003estimating, mackenzie2005designing}. Occupancy probability depends on random effects and $\boldsymbol{X}$, which represents an array of occupancy covariates; $\boldsymbol{\beta}$ is a vector of coefficients including the intercept. The second submodel describes the observation process \citep{mackenzie2003estimating, doser2022spOccupancy}. The species detection history $y_{itj}$ is conditionally related to the latent occupancy $z_{it}$, meaning that for a truly occupied site and primary occasion $z_{it}=1$, the species will be detected in one individual secondary occasion $j$ with probability $p_{j}$. If unoccupied the species can not be detected with $\mathbb{P}(y_{itj}=0 | z_{it}=0) = 1$. Detection depends on random effects and $\boldsymbol{V}$, which is the set of detection covariates; $\boldsymbol{\alpha}$ is a vector of coefficients including the intercept (detection at average covariate values) and slopes which depict the effect of covariates on detection. These components are common to all candidate models (Table \ref{tab1}). 

% Do the table for the three candidate models
\begin{table}[htp]
\centering
\caption{List of candidate models evaluated through simulations. \texttt{stPGocc}: model with spatial and temporal autocorrelations. \texttt{tPGocc}: model with AR(1) temporal autocorrelation alone. \texttt{RW}: model with random walk temporal autocorrelation alone. The terms in equations are explained in the text.}

\begin{tabular}{| l | c |} 
 \hline
 Submodel/parameterization & Formula \\ [0.5ex] 
 \hline
 \textit{Occupancy} &   \\
    - \texttt{stPGocc} & $\text{logit}(\psi_{it}) = \boldsymbol{X}\boldsymbol{\beta} + \omega_{i} + \eta_{t}$ \\
     - \texttt{tPGocc} & $\text{logit}(\psi_{it}) = \boldsymbol{X}\boldsymbol{\beta} + \eta_{t}$ \\
     - \texttt{RW} & $\text{logit}(\psi_{it}) = \boldsymbol{X}\boldsymbol{\beta} + b_{t} + u_{i}$  \\
\textit{Detection} &   \\
    - Without year random effects &  $\text{logit}(p_{itj}) = \boldsymbol{V}\boldsymbol{\alpha}$ \\
    - With year random effects & $\text{logit}(p_{itj}) = \begin{bmatrix}\boldsymbol{V} & \boldsymbol{Z} \end{bmatrix} ~\begin{bmatrix} \boldsymbol{\alpha} \\ \boldsymbol{\gamma}\end{bmatrix}$ \\  [1ex]
 \hline
 \end{tabular}
 \label{tab1}
\end{table}
\newpage

What differed between the models were the random effects (Table \ref{tab1}). The \texttt{stPGocc} model is a MSOM with spatially and temporally structured random effects, meaning that it handles spatial and temporal autocorrelations. More importantly, autocorrelations account for missing covariates, and provide a sort of fractional replication to heterogeneous mixed-design data by enabling the sharing of occupancy information between sites and primary occasions \citep{doser2024fractional}. In this model, the spatially structured random effects $\omega_i$ are derived from an exponential autocorrelation model with parameters $\boldsymbol{\theta}_{\omega}=(\phi,~\sigma^2)$, which determine the decay and variance of occupancy in space. The temporally structured random effects $\eta_t$ are derived from a zero-mean AR(1) model with parameters $\boldsymbol{\theta}_{\eta}=(\rho,~\sigma^2_T)$, which determine the correlation and variance of occupancy between primary occasions or years.

Recent assessments of the \texttt{stPGocc} model revealed identifiability issues for spatial and temporal autocorrelation parameters $\boldsymbol{\theta}_{\omega}$ and $\boldsymbol{\theta}_{\eta}$ \citep{belmont2024spatiotemporal, luza2026evaluating}. Thus, as an alternative option to this model, the second candidate model -- \texttt{tPGOcc} -- is simpler in the sense it has only the temporally structured random effects $\eta_t$ obtained from an AR(1) model (Table \ref{tab1}). 

The third candidate model was the random walk model (\texttt{RW}) \citep{outhwaite2018prior}. It has temporally structured random effects $b_t$ derived from a random walk model (equivalent to a AR(1) model with $\rho=1$), which allows the sharing of occupancy information between years. The model also has spatially unstructured site random effects $u_{i}$ that control for uneven sampling in space, since some sites can have more data than others \citep{isaac2014statistics, outhwaite2018prior}. 

The three models described above were built without and with year random effects (hereafter `RE') in the detection submodel. In the first case there was a single intercept $\alpha_0$ for all $t$ (Table \ref{tab1}). In the RE formulation, $\boldsymbol{\gamma}$ is the vector of random effects with length $T$, so the intercept vary over the years due to the influence of $\gamma_t$. Values of $\boldsymbol{\gamma}$ originated from a Normal distribution $\mathcal{N}(0,\sigma^2)$ with zero average and variance $\sigma^2$ to be estimated. The $\boldsymbol{Z} \in \mathbb{R}^{i \times t}$ is the design matrix of RE, whose levels are the years. We expected the RE formulation to handle trends in the amount of data much better than the single-intercept strategy \citep{vanstrien2013occupancy, dennis2017efficient}. 

The \texttt{stPGocc} and \texttt{tPGOcc} models were implemented using the respective functions implemented in the \texttt{spOccupancy} R package \citep{doser2022spOccupancy}. The \texttt{RW} model was written in BUGS language and fitted to data using the \texttt{jagsUI} R package \citep{kellner2024jagsUI}. The full description of the three models can be found in the Online Supporting Information B. 

\subsubsection{Simulation settings, sampling designs, and model evaluation}

The true occupancy state $z_{it}$ was produced for each scenario of temporal autocorrelation strength and variance ($n=6$ scenarios) and simulation run. Next, we sampled observations $y_{itj}$ from $z_{it}$ with four different sampling designs (Supporting Information B, Figs. B.1 - B.5). The number of secondary occasions $J$ deployed to each site and primary occasion varied between designs, and was defined through a Poisson distribution \citep{luza2026evaluating}. In non-standardized sampling designs (designs A and B), the number of sites and secondary occasions increased over time, but they increased more steeply in A than B. In more standardized designs (designs C and D), the number of sampled sites was relatively constant over time, but the amount of within-year replication was higher in C (up to $J=6$) than D (up to $J=2$, as in \citet{doser2024fractional}). Further details about true parameter values, sampling designs and simulation settings can be found in the Online SI B.

We analysed $n=30$ simulated datasets per scenario and sampling design using the \texttt{stPGocc}, \texttt{tPGOcc}, \texttt{stPGocc.RE} and \texttt{tPGOcc.RE} models, and analysed $n=21$ simulated datasets with the \texttt{RW} model and $n=16$ datasets with the \texttt{RW.RE} model due to computational issues and long processing times. Thus, subsequent accuracy and precision assessments were based on the analysis of 3,768 datasets (\texttt{RW}: $n=504$ + \texttt{tPGOcc}: $n=720$ + \texttt{stPGocc}: $n=720$ + \texttt{RW.RE}: $n=384$ + \texttt{tPGOcc.RE}: $n=720$ + \texttt{stPGocc.RE}: $n=720$), which we considered to be an adequate sample size for model evaluation. Estimator accuracy and precision were evaluated for each model, scenario and sampling design by comparing true and estimated annual occupancies. Accuracy metrics were the mean squared error (MSE) and 95\% coverage (percentage of simulations where the true parameter value was inside the 95\% Credible Interval (CI)). The 95\% CI width represented precision.

\subsubsection{Simulation results}

\begin{figure}[htbp]
    \centering
    \includegraphics[width=1\linewidth]{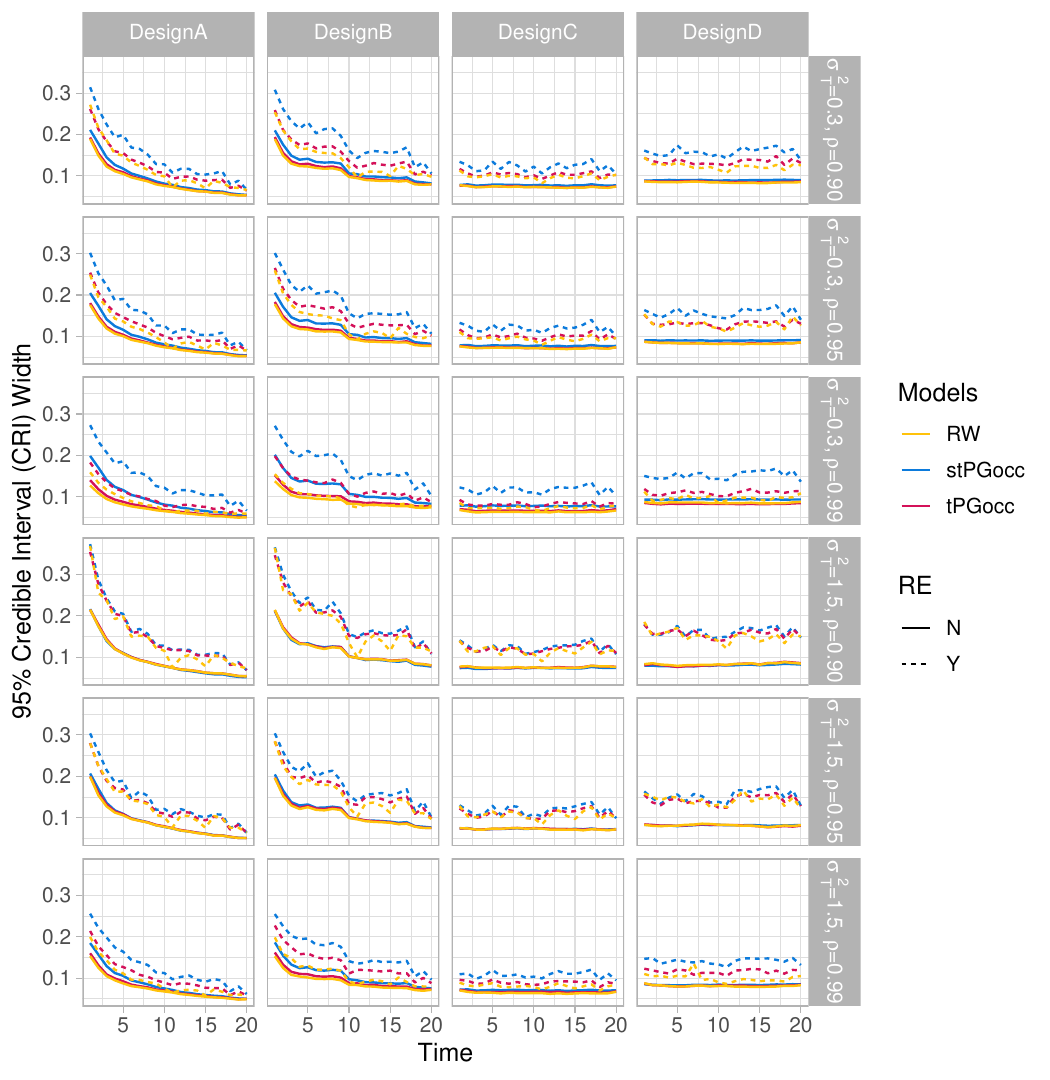}
    \caption{Analysis of occupancy estimator precision, as quantified through the width of the 95\% credible intervals around the annual occupancy estimates $\bar{z}_{\bullet,t}$. The  lower the value, the better the precision. Temporal autocorrelation scenarios are shown along the rows and sampling designs along the columns. Primary occasions (years) are shown in the x-axis. Parameterizations of occupancy models are shown in the key. `RE' stands for the inclusion  (Y=yes, N=no) of year random effects in the detection submodel of each occupancy model.}
    \label{fig:CI_width_comparison}
\end{figure}

Simulation results showed that MSE was low and coverage nominal (the true parameter fell inside the CI bounds for more than 95\% of the simulated datasets) across models, autocorrelation scenarios, and sampling designs (Figs. B.1-B.5). The relationship between true and estimated occupancy probabilities coincides almost perfectly with the $1:1$ line in all comparisons (Figs. B.6). We found that the \texttt{tPGocc.RE} model with year random effects in the detection submodel performed better than the other models. This model recovered true annual occupancy values with better levels of accuracy and precision than the other models (Figs. B.6-B.9), while providing fair (wide, but not excessively so) uncertainty estimation when data quantity was smaller (Fig. \ref{fig:CI_width_comparison}). In addition, it estimated the temporal autocorrelation parameters $\rho$ and $\sigma_T^2$ with less bias than the other models (Figs. B.10-13). Finally, the \texttt{tPGocc.RE} was computationally faster than the other models: it was possible to conclude one simulation run in $\sim$ 10 min. with the \texttt{tPGocc.RE} model, whereas the others take much longer to conclude the same task (\texttt{stPGocc.RE}: $\sim$ 20 min., \texttt{RW.RE}: $\sim$ 120 min.).

\newpage

\subsection{Empirical occupancy analyses}
\label{empirical_occupancy_analyses}
Based on the simulation results, we fitted the \texttt{tPGocc.RE} to butterfly data. Site occupancy probability was modeled in function of an array of covariates $\boldsymbol{X}$ that varied only across sites, so temporally autocorrelated random effects could help to account for unexplained temporal variation in occupancy probability \citep{doser2024fractional}. Occupancy covariates in $\boldsymbol{X}$ were the scaled values of latitude, longitude, elevation, and cover of grasslands, forests, urban/constructed areas and crops at each 1 x 1 km$^2$ cell. Land cover data were obtained from the \textit{Centre d'Etudes Spatiales de la Biosphère} (CESBIO), and elevation data from the Digital Elevation Model over Europe (EU-DEM) (see Data Availability Statement). The other covariates were extracted from our butterfly data. Detection was modeled in function of year random effects and a set of covariates $\boldsymbol{V}$ that varied across sites, years, and/or months (secondary occasions). The detection covariates were the scaled values of latitude, number of observers, sampling month (linear and squared effect) obtained from the butterfly dataset, and cover of urban structures and non-water land cover (cover of all terrestrial habitats pooled together) from CESBIO data.  

We compared the goodness-of-fit of the \texttt{tPGocc.RE} model (Table \ref{tab1}) with the goodness-of-fit of a \texttt{tPGocc.RE} model including the Departments of Nouvelle-Aquitaine as random effects in the occupancy submodel: 

\begin{equation}
\text{logit}(\psi_{it}) = \begin{bmatrix}\boldsymbol{X} & \boldsymbol{D} \end{bmatrix} ~\begin{bmatrix} \boldsymbol{\beta} \\ \boldsymbol{\nu}\end{bmatrix} + \eta_{t}    
\label{eq:RE-occ}
\end{equation}
Where $\boldsymbol{D} \in \mathbb{R}^{i \times d}$ is the design matrix with the attribution of each department $D={d_1,..., d_{12}}$ to each cell $i$, and $\boldsymbol{\nu}$ is the vector of department random effects. Departments were included to account for differences in environmental and socioeconomic characteristics of sites not captured by the covariates.

The goodness-of-fit of each model fitted to individual species data was evaluated through posterior predictive checks and Bayesian P-values \citep{kery2016applied, gabry2019visualization}. Posterior predictive checks enabled us to assess how well a model reproduces the features of the dataset. As our goal was to evaluate temporal trends, we evaluated the fit through the graphical comparison of the annual number of sites with detection in the observed data vs. the annual number of sites obtained from data simulated under the model (accounting for all posterior distribution draws of the parameters). We also compared the number of sites with detection between observed vs. simulated data using Bayesian P-values calculated from Chi-Squared and Freeman-Tukey discrepancy statistics \citep{kery2016applied}. 

The model for each species was configured with three Monte-Carlo Markov Chains (MCMC), each one with 40,000 iterations, burn-in of 35,000 iterations, batch length of 100 iterations, and thinning each 50 iterations. These settings yielded 300 posterior distribution draws per parameter. R-hat statistics and prior-posterior overlap \citep{youngflesh2018mcmcvis} were also evaluated and are shown in the ShinyApp associated to this study (see Data Availability Statement).

\subsection{Comparison of annual occupancy with the abundance index from standardized data and red lists}

%The posterior distribution draws of the estimated annual occupancy were used to analyse variation and uncertainty in butterfly occupancy in Nouvelle-Aquitaine over time, to evaluate the quality of the dataset to produce sensible annual occupancy estimates, and to calculate decline probabilities from occupancy estimates.

Annual occupancy for a given species was obtained by averaging the latent occupancy states across all sites for each year $t$, using $\bar{z}_{\bullet,t} = {\frac{1}{I}\sum_{i=1}^{I}~\hat{z}_{it}}$. The naïve annual occupancy was calculated as the number of sites with at least one detection divided by the total number of sites sampled per year, i.e. $\bar{y}_{\bullet,t} = {\frac{1}{I}\sum_{i=1}^{I}~{y_{it}}}$, where $y_{it}=\max(y_{itj})$ across the $J$ secondary occasions for a given site and year. These quantities were represented in a trend plot ($x$=year, $y$=occupancy). In the main text, we show plots for 24 selected species (12 threatened, 12 non-threatened). Plots of all species are available in the associated ShinyApp.

Using the annual occupancy estimates, we evaluated species-specific occupancy difference and probability of occupancy decline over time. Occupancy difference consisted in the absolute difference between the average site occupancy in 2024 and occupancy in 2005, considering each posterior draw of the occupancy in 2005. By doing this we assigned greater importance to occupancy in the baseline year, while also accounting for occupancy uncertainty (wider credible intervals) in the first year of the time series. The probability of decline was calculated as the proportion of the posterior distribution draws of occupancy in 2005 that were higher than the average occupancy in 2024. %Also, the consideration of the posterior draws enabled us to obtain 95\% Credible Intervals (CI) around average absolute differences in occupancy. 

We also calculated the relative difference in occupancy (and 95\% CI) to assess the percentage of loss or gain of area of occupancy for each species. We compared the relative difference in occupancy with the IUCN decline thresholds of $\ge$ 80\%, $\ge$ 50\% and $\ge$ 30\% that define Critically Endangered (CR), Endangered (EN), and Vulnerable species (VU), respectively. These values were taken as provided from IUCN population reduction criterion `A' \citep[p.16]{natural2024iucn}. 
 
To summarize species occupancy differences, we tallied species with a difference below and above zero to define declining and increasing species, respectively. In addition, we tallied species by considering only those with 80\% and 95\% CI bounds not including the zero (i.e. those species showing the most consistent decline or increase).

We estimated the current area of occupancy (AOO) of each species from the observed data (naïve AOO) and model output (estimated AOO). AOO is part of IUCN criteria `A' and `B', which take into account a species' area of occupancy and its reduction or expansion over time to assign the threat status \citep{natural2024iucn}. The estimated area of occupancy, corrected for imperfect detection, was obtained from the binary occupancy state $\hat{z}_{it}$. In its turn, the naïve AOO was obtained from $y_{it}$. To match with IUCN recommended spatial resolution for assessments \citep[p.54-55]{natural2024iucn}, the binary occupancy state $\hat{z}_{it}$ and the observed occupancy $y_{it}$ were extracted for each $1 \times 1$ km sampled cell, and then aggregated (up-scaled) to the $2 \times 2$ km resolution considering the maximum value of $\hat{z}_{it}$ and $y_{it}$ among the $i=1, ..., I^*$ $1 \times 1$ km cells inside the larger $2 \times 2$ km cells. Estimated and naïve AOO calculation considered estimates and observations from 2015 to 2024, to represent the geographic distribution of each butterfly species in the most recent decade. Estimated and naïve AOO were obtained by multiplying cell area ($4~\text{km}^2$) by the occupied number of $2\times2$ km cells. We did this calculation for the $n=300$ posterior distribution draws of $\hat{z}_{it}$, thereby generating IUCN-recommended 90\% credible intervals around the point-estimate (median) of estimated AOO. As a final step, we compared these values with IUCN AOO thresholds (criterion B) to classify species as Vulnerable ($<2,000~\text{km}^2$), Endangered ($<500~\text{km}^2$) and Critically Endangered ($<10~\text{km}^2$) \citep{natural2024iucn}.

We used Pearson's correlation coefficient to evaluate the association between estimated annual occupancy, naïve occupancy, and the Generalized Abundance Index (GAI) of each species \citep{dennis2016generalized}. We applied the GAI to count data obtained through standardized butterfly survey data from the French Butterfly Monitoring System (STERF), which is the only national database of butterfly counts. STERF is part of the European Butterfly Monitoring System (eBMS), and data produced so far in the program support analyses to identify butterfly trends and phenology patterns at continental, national, and intra-national levels \citep{dennis2016generalized, schmucki2016regionally, vanswaay2025grassland, agnoux2026contribution}. STERF data sink to eBMS, as well as to the French Natural Museum System (SINP) and to FAUNA Wildlife Observatory. Although there are some STERF data in butterfly data we obtained from FAUNA, they contributed little to the analysed dataset: STERF contributes only 5.7\% of the records in the dataset ($n=22,559$ out of the $n=395,547$ observations in the entire dataset), covers only $n=45 ~ 1\times1$ km cells in the study area, and is one of the $900+$ projects we gathered data from FAUNA database.

In our study, STERF data were gathered from eBMS data curators (see Data Availability Statement), and the counts were averaged at the $1\times1$ km cell level using the same systematic grid of Nouvelle-Aquitaine as used in occupancy analyses. Data aggregation yielded $n=45$ cells with count data from 2006 to 2024, and an average $\pm$ SD of $20.63\pm4.15$ survey weeks per year (yearly visits), with a range of 13-27 weeks. An average of 9.8 transects (SD = 3.47) were sampled yearly in Nouvelle-Aquitaine, and transects were sampled in $3.8\pm3.79$ years. The low number of transects and sites in Nouvelle-Aquitaine reflects the uneven geographical representation of STERF surveys across France, where the majority of transects were executed in central (Tours) and northern areas of the country (around Paris and Rouen; Fig. A.1). 

STERF counts were used to calculate the Generalized Abundance Index (GAI) for the studied butterflies. The GAI is a two-step index of annual abundance estimation for taxa showing complex annual cycles and seasonal variability in abundance \citep{dennis2013indexing, schmucki2016regionally}. The abundance index $\text{GAI}_{itj}$ was first estimated by considering each unique site (cell) surveyed in one year as one site $i$, and each surveyed week $j$ within one year $t$ as one sampling occasion. Weekly variation in abundance was modeled in function of splines, which were assumed to be the same for all sites. The splines were allowed to vary over the years, since the annual data were modeled separately \citep{dennis2016generalized}. In the second step, we used GLMs with a negative binomial distribution to estimate the annual abundance index \citep{dennis2013indexing}; Poisson GLMs were used if convergence issues occurred in the GLM with a negative binomial distribution. Here, the $\text{GAI}_{itj}$ was modeled as a function of the year and site identity (both considered as factors) to estimate the annual index of abundance $\text{GAI}_{t}$. Note that the information regarding site and survey week is aggregated in this second step of analysis. We did not consider the zeros from STERF data because they are ambiguous and can represent either true or false absences. It is beyond the study scope to correct STERF counts for imperfect detection. Finally, the $\log(\text{GAI}_t)$ was used as the abundance index in Pearson's correlation analysis. It was estimated for 65 species (out of 101 in the STERF dataset) present in our occupancy dataset and that had observations in at least three different years and five different 1 x 1 km cells. The GAI index was estimated using functions of the \texttt{rGAI} package of R.      

%The association between metrics of population status -- GAI, estimated occupancy and naïve occupancy -- was calculated through Pearson's correlation coefficient. %already said above
%Correlations were represented in a biplot with the correlation between GAI and occupancy estimates $\hat{z}_{\bullet,t}$, hereafter $\rho=(GAI,~Occupancy)$, represented on the x-axis, and the correlation between GAI and naïve occupancy ${y_{\bullet,t}}$, hereafter $\rho=(GAI,naïve~occupancy)$, represented on the y-axis. Correlations were calculated from data of the 65 species with all metric values, and considered only values for years with estimates in GAI data. Correlations between $\rho=(GAI,~Occupancy)$ were calculated for each posterior draw of the estimated occupancy, enabling us to represent correlation uncertainty (95\% credible intervals). % I think these details can be omitted and are presented in some legends.

Next, we evaluated whether the three metrics ($\text{GAI}_t$, naïve occupancy $\bar{y}_{\bullet,t}$, estimated occupancy $\bar{z}_{\bullet,t}$) produce similar insights about species trends (decline or increase). To do so, we calculated the population growth rate for each metric (illustrated below for GAI) by comparing the values of the final year $T$ against the baseline year $t=1$:

\begin{equation}
\text{GR} = \frac{\text{GAI}_{T}}{\text{GAI}_{t=1}} 
\label{eq:eq-GR}
\end{equation}

%The $GR$ shows how large or small the metric -- whether estimated $\hat{z}_{\bullet,t}$, naïve occupancy $y_{\bullet,t}$, or abundance $\text{GAI}_t$ -- is in the final year $T$ relative to the baseline. % I think that's obvious what a growth rate does
We used the natural log of $\text{GR}$, $\log(\text{GR})$, to allow a better comparison between occupancy and abundance and improve visualization. %For example, if the metric values are equal between $t=1$ and $T$ then $\log(GR)=0$, which depicts absence of change. In contrast, if the value at $t=1$ is higher that $T$ then $\log(GR)<0$, depicting a decrease in abundance/occupancy. We calculated $\log(GR)$ of each species and metric for years with GAI data, since this index is not estimated for years with missing data. Thus, the first and last year used to calculate $\log(GR)$ varied across species. For this reason, the $\log(GR)$ results based on estimated occupancy may differ from the results considering the difference in occupancy. However, we used $\log(GR)$ exclusively to evaluate the correspondence between estimated and naive occupancy and the abundance index, and not for comparison with other metrics used in the study. % this is useful to retain for us but perhaps it can be omitted or put in SI if need be
We then classified the $\log(\text{GR})$ based on each metric into five categories to summarize species trends and help to identify the strength of population decline and increase (Table \ref{tab2}).

\begin{table}[htp]
\centering
\caption{Cutoffs and interpretation of $\log(\text{GR})$ classification. The asterisks `*' depict the `loser' (declining) category. Percentages shown in the column `Interpretation' represent the complement of the exponent of the growth rates: $1-e^{\log(\text{GR})}$.}
  \begin{tabular}{| l | c | c | c |} 
 \hline
 Trend & $\log(\text{GR})$ & Interpretation \\ [0.5ex] 
 \hline
    Strong decrease* & [-Inf, -0.7] & Metric was at least 50\% lower in $T$ than in $t=1$\\
    Decrease* & (-0.7,-0.05] & Metric was 50\% to 5\% lower in $T$ than in $t=1$\\
    No change & (-0.05,0.05] & Metric was 5\% lower or higher in $T$ than in $t=1$\\
    Increase & (0.05,0.7] & Metric was 5\% to 50\% higher in $T$  than in $t=1$\\
    Strong increase & (0.7,Inf] & Metric was at least 50\% higher in $T$ than in $t=1$\\ [1ex]
 \hline
 \end{tabular}
 \label{tab2}
\end{table}

Finally, we used a threshold analysis to test the correspondence between the probability of decline, the relative occupancy difference, and the threat categories from our compilation of red lists. %This is akin to an optimal thresholds' analysis often used to determine the most adequate cutoff to achieve correct classifications. 
Here, the main objective was to find the probability of decline that classify all threatened species as such. We thus computed the cutoff $p_{\text{decline}}^*$ as the minimum of all threatened species decline probabilities. It is optimal in the sense that any larger threshold would classify red-listed species as non-threatened based on decline probabilities. We interpret the probability of decline in relation to the relative decline in occupancy, given that a high probability of decline can appear for species that show precise occupancy estimates and little annual occupancy changes. We then used this optimal cutoff to revise the classification of Data Deficient (DD) and Near-Threatened (NT) species in the red lists, most specifically to find currently non-threatened species with probabilities of decline higher than the optimal cutoff, and showing relative occupancy declines exceeding 30\% (IUCN Vulnerable category). However, it is likely that, among the 24 threatened species, some have low decline probabilities because the formulation of red lists uses other criteria (e.g. population size, extent of occurrence, abundance trends, population viability analysis) beyond occupancy to define threat status. Thus, the optimal cutoff $p_{\text{decline}}^*$ could be excessively conservative. As an alternative, we used the median decline probabilities among all threatened species as $p_{\text{decline}}^*$, and then revised the classification of the 28 DD and NT species accordingly.

\subsection{Sensitivity analyses}

Using the results of the model with department random effect, we evaluated result sensitivity to the choice of  baseline year and decline metric. Defining a baseline year is often arbitrary, and generally the first year with data is used for this purpose. However, considering different baseline years can affect inference on trends, since species occupancy in the first year might not represent a baseline state because that year could be atypical and/or there was bias in the selection of sites to start population monitoring \citep{duchenne2022controversy, fournier2019site}. To evaluate the possible caveats of choosing 2005 as the baseline year, we reanalysed occupancy trends and decline probabilities using each year $t \in \{2006, 2007, ..., 2011\}$ as baseline year for comparisons.

The choice of the trend metric is also important. For instance, the absolute difference in occupancy uses only information from $t=1$ and $T=20$ to define the trend. By doing so we might be overlooking population fluctuations that occurred within this interval, or could be doing faulty inference on trends due to abnormal events that occurred in the last year. To access the implications of our metric choice, we compared the differences in occupancy with the coefficients of year effect from a linear regression fitted to $\bar{z}_{\bullet,t}$ in function of year (e.g. \cite{dennis2013indexing}). These comparisons also considered the different baseline years described above. Methodological details and results are shown in the Online Supporting Information C.

All analyses presented in this study were done using the R programming environment (version 4.5.2) \citep{rcoreteam2025R}.

\newpage

\section{Results}

\subsection{Goodness-of-fit and comparison of models}

\begin{figure}[htbp]
    \centering
    \includegraphics[width=1\linewidth]{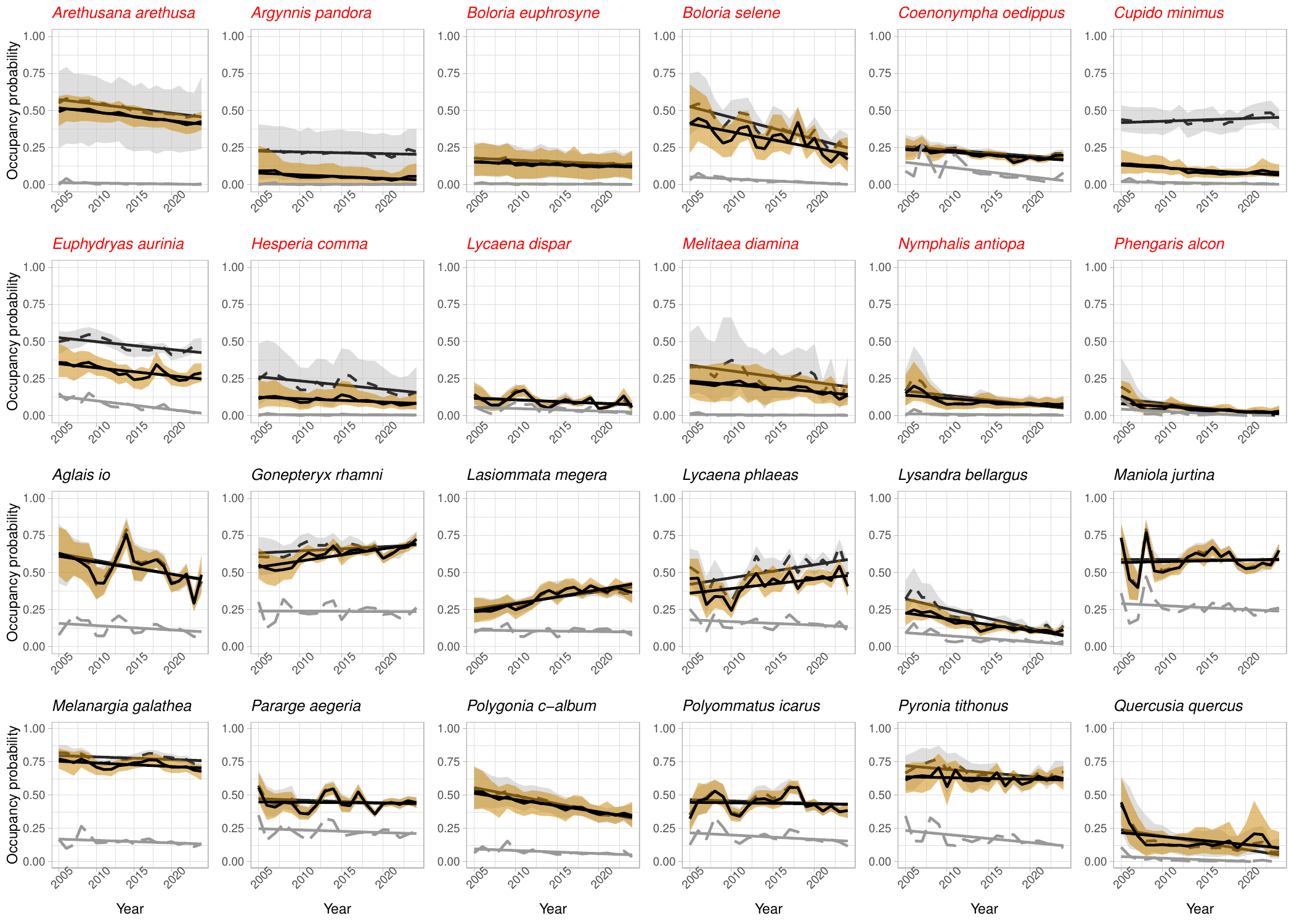}
    \caption{Annual occupancy of 24 butterfly species between 2005 (baseline year) and 2024 in Nouvelle-Aquitaine, SW France. The annual occupancy of twelve red-listed species is shown in the two top rows (scientific names in red), and annual occupancy of twelve not threatened species is shown in the two bottom rows. We plotted the results of the \texttt{tPGocc.RE} model with and without department random effects to show their differences. Occupancy estimates with orange credible intervals (CI) and solid black line represent the results of the \texttt{tPGocc.RE} model with department random effects. The occupancy estimates with gray CI and dashed black line represent the results of the \texttt{tPGocc.RE} model without department random effects. Finally, the gray and thick like in the bottom of each plot depicts the naïve occupancy. The straight lines are the linear trends derived from a linear model with year as predictor of annual occupancy.}
    \label{fig:estimated_trends}
\end{figure}

Graphical posterior predictive checks and Bayesian P-values (BPV) demonstrated a good-to-perfect fit for both the \texttt{tPGocc.RE}  with department random effects and the \texttt{tPGocc.RE} without these effects to species' data (Supplementary Fig. A.2). However, some important differences emerged when evaluating each species and model individually. In fact, the observed and simulated yearly number of sites with detection were identical between the \texttt{tPGocc.RE} models with and without the department random effects for common species like \textit{Aglais io}, \textit{Maniola jurtina}, \textit{Pyronia tithonus}, \textit{Polyommatus icarus}. However, we found a tighter relationship between observed and simulated yearly number of sites when considering the  \texttt{tPGocc.RE} model with department random effects for rarer and less detected species such as \textit{Boloria selene}, \textit{Argynnis pandora}, \textit{Cupido minimus} and \textit{Euphydryas aurinia}. This model also produced lower annual occupancy values -- which is reasonable for rare species -- and more precise occupancy trends than the model without department random effects (Fig. \ref{fig:estimated_trends}). The graphical posterior predictive checks and the occupancy maps of all species are shown in our ShinyApp (see Data Availability Statement). 

As we found advantages of using department random effects, and their presence did not harm the quality of model fit, we proceeded evaluations of butterfly occupancy trends using the \texttt{tPGocc.RE} model with department random effects in the occupancy submodel and year random effects in the detection submodel (in addition to the other occupancy and detection covariates mentioned in Section \ref{empirical_occupancy_analyses}). However, it is worth to mention that, for some species, the occupancy estimates were unreliable in any of the fitted models, therefore the results require careful interpretation. Examples include threatened species with scarce data such as \textit{Arethusana arethusana} and \textit{Hipparchia semele}, for which occupancy trends were uncertain, excessively high and stable, which did not correspond to their threat status and distribution knowledge (Fig. \ref{fig:estimated_trends}).

\subsection{Annual occupancy estimates from empirical data}

\begin{figure}[htbp]
    \centering
    \includegraphics[width=1\linewidth]{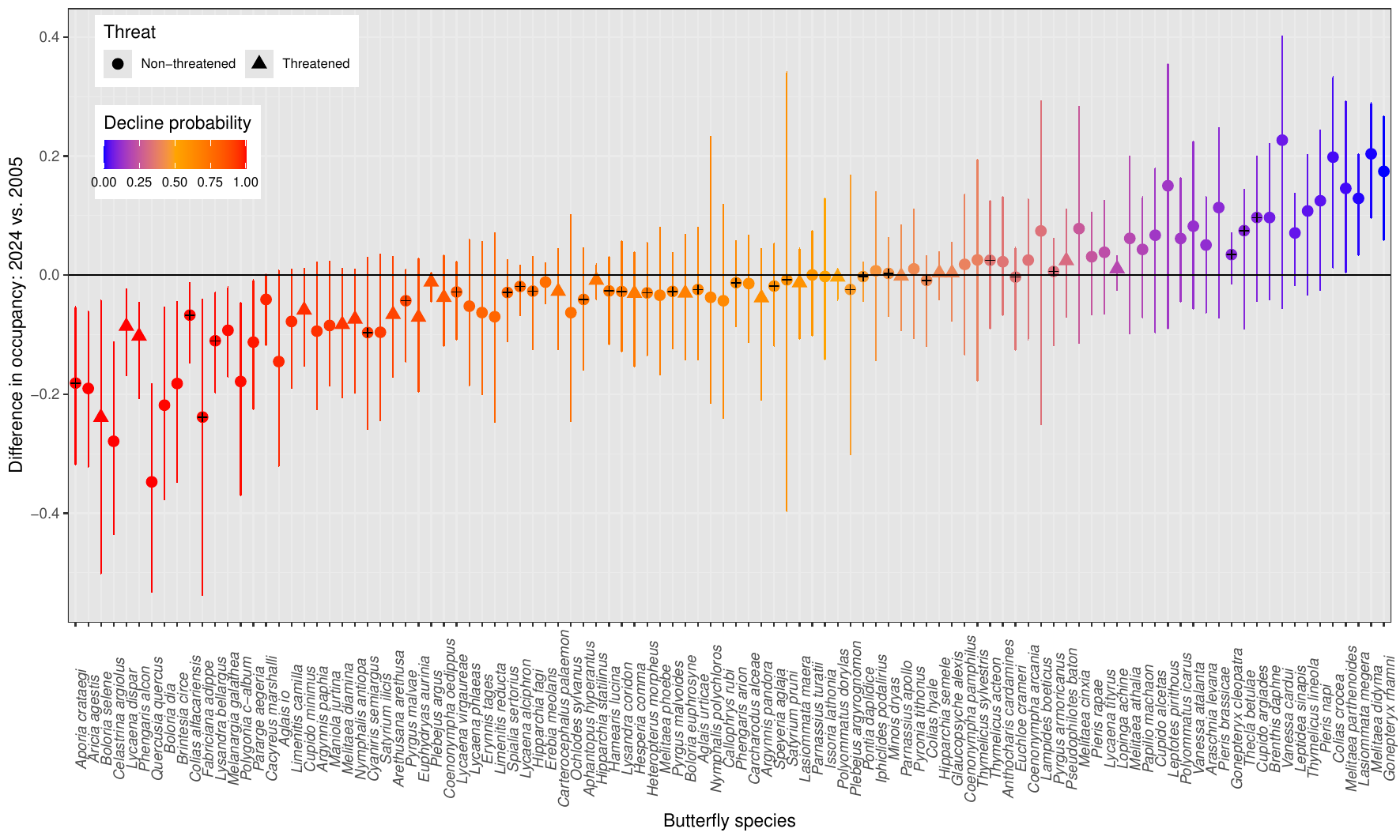}
    \caption{Difference in butterfly occupancy between 2005 (baseline year) and 2024 in Nouvelle-Aquitaine, SW France. Occupancy was estimated with the  \texttt{tPGocc.RE} model with department random effects. The horizontal like depicts the zone of no difference in occupancy between years. The error bars indicate the lower and upper CI around difference values (calculated using $n=300$ posterior distribution draws of annual occupancy). The decline probability is depicted as a gradient of point colors (in the key, red represents higher decline probability). The point shape depicts the species threatening status in Nouvelle-Aquitaine following the compilation of red lists from Aquitaine, Poitou-Charentes, and Limousin. The `+' signal depicts, among non-threatened species, those classified as Data Deficient and Near-Threatened species.}
    \label{fig:decline_prob}
\end{figure}

Sixty-five out of the 104 species (62.5\%) showed an absolute difference in occupancy lower than zero (i.e. they declined in occupancy from 2005 to 2024). Thirteen of the 104 species (12.5\%) showed an absolute average difference in occupancy $\le-0.1$, five $\le-0.2$, and one $\le-0.3$ (Fig. \ref{fig:decline_prob}). The 95\% Credible Interval bounds associated to the absolute occupancy differences were lower than zero for 15 butterfly species (14.4\%), while they were greater than zero for only five species (4.8\%). 

In terms of species decline probability, defined as the proportion of posterior distribution draws of occupancy in 2005 that were higher than the point estimate of occupancy in 2024, we found that 32 species (30.7\%) showed a probability of decline $\ge$ 80\% (i.e. 2005 occupancy exceeded the 2024 point estimate with at least 80\% certainty). Of these, ten are currently threatened species (Fig. \ref{fig:decline_prob}). Nineteen species (18\%) showed probabilities of decline $\ge$ 95\%. Of these, four are threatened species according to the red lists of former administrative regions: \textit{Phengaris alcon, Boloria selene, Cupido minimus, Lycaena dispar} (Fig. \ref{fig:decline_prob}). 

The relative occupancy difference between 2005 and 2024 was $-5.75\%$ in average across species. Considering a probability of decline of 80\%, thirty-two species had a relative occupancy difference of -10\%, 22 species had -30\%, and eight had -50\%. With a decline probability of 90\%, the numbers were 25, 19 and seven species. Eight species showed a loss of occupancy exceeding 50\% over the two decades of study, among them \textit{Quercusia quercus} (average and 95\% CI of $-77.87\%~[-86.77, -64.54]$), \textit{Phengaris alcon} ($-77.41\%~[-86.26, -71.33]$), \textit{Colias alfacariensis} ($-66.13\%~[-54.29, -72.55]$), \textit{Fabriciana addipe} ($-65.49\%~[-80.84, -52.50]$), \textit{Lycaena dispar} ($-60.32\%~[-60.35, -55.05]$) and \textit{Boloria selene} ($-58.14\%~[-59.41, -52.51]$) (Supplementary Fig. A.3). Eight species showed a gain of occupancy exceeding 50\% over the study period, among them \textit{Melitaea didyma} ($131.50\%~[67.64, 310.19]$), \textit{Vanessa cardui} ($100.56\%~[19.42, 544.65]$), \textit{Colias crocea} ($74.32\%~[15.79, 217.79]$), \textit{Thymelicus lineola} ($65.80\%~[21.01, 168.17]$), and \textit{Gonepteryx cleopatra} ($60.53\%~[19.57, 180.54]$) (Supplementary Fig. A.3). Three out of the 24 threatened species showed 100\% decline probability and relative occupancy decline $>$50\%: \textit{Phengaris alcon, Boloria selene} and \textit{Lycaena dispar}. Interestingly, the relative differences based on estimated and naïve occupancy agreed for species showing the most severe declines. However, naïve occupancy indicated severe decline for species showing milder relative declines in estimated occupancy, and also showed more extreme increases in occupancy than the estimated occupancy (Supplementary Fig. A.3). 

\begin{figure}[htbp]
    \centering
    \includegraphics[width=0.81\linewidth]{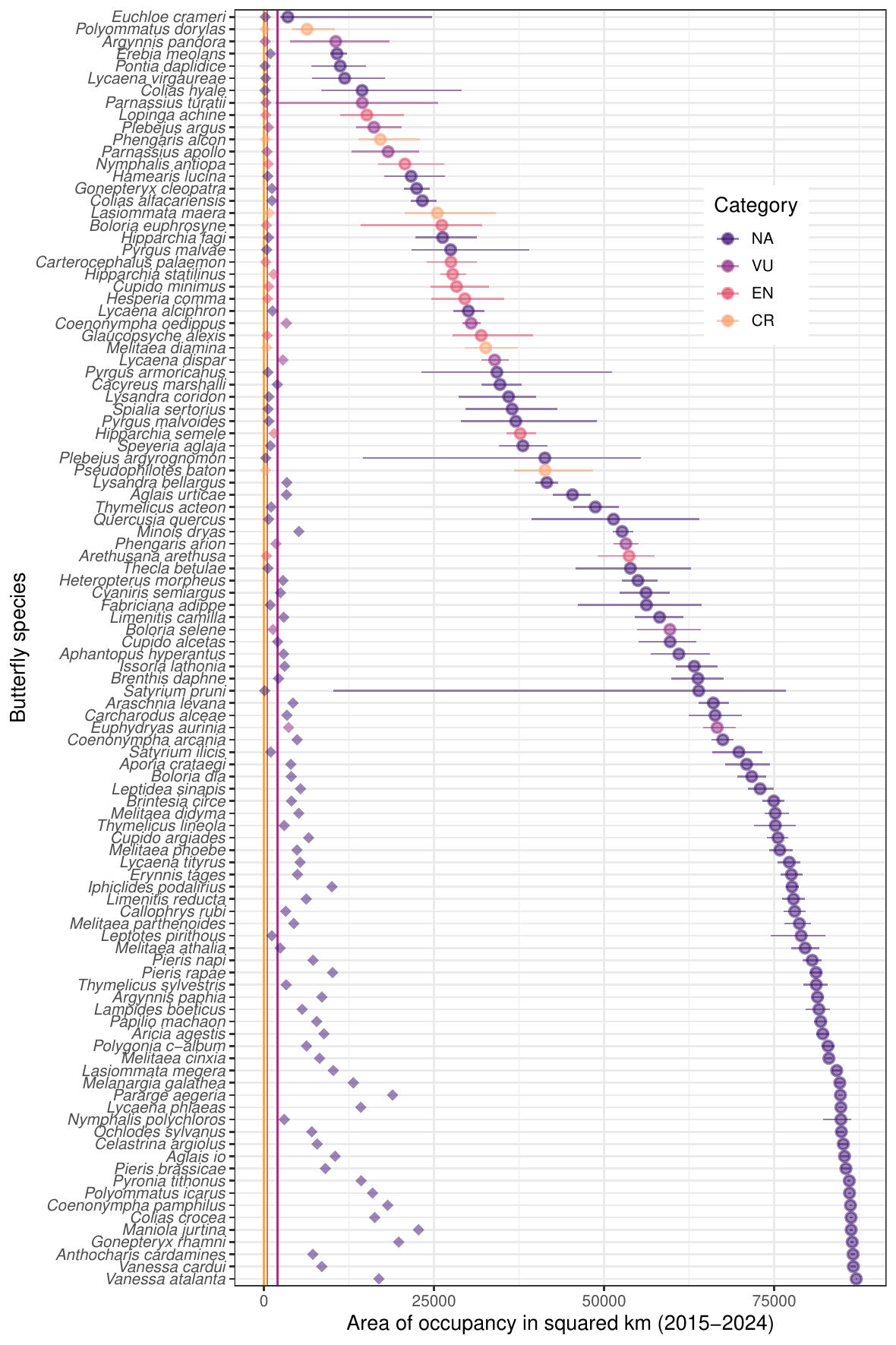}
    \caption{Median of the estimated area of occupancy (point) and naïve area of occupancy (diamond) of 104 butterfly species in Nouvelle-Aquitaine, SW France, from 2015 to 2024. Occupancy was estimated with the  \texttt{tPGocc.RE} model with department random effects. The error bars show the IUCN-recommended 90\% credible intervals around median estimates. The vertical colored bars show IUCN thresholds of occupancy area. Orange: `Critically Endangered' (CR), red: `Endangered' (EN), purple: `Vulnerable' (VU). `NA' are non-threatened species (Least Concern, Near Threatened, Data Deficient, Undetermined).}
    \label{fig:AOO}
\end{figure}

The area of occupancy (AOO) estimated from the models was larger than the naïve AOO for all 104 species (Fig. \ref{fig:AOO}). The naïve AOO was small in general, being smaller than 2,000 km$^2$ for 47 species (45\%), and smaller than 500 km$^2$ for 19 species (18\%). In contrast, the average of estimated AOO was larger than 2,000 km$^2$ for all species, with the lower 90\% CI bound below this threshold only for \textit{Parnassius turatii} (Fig. \ref{fig:AOO}).

\subsection{Comparison of estimated and naïve occupancy with the Generalized Abundance Index (GAI)}

\begin{figure}[htbp]
    \centering
    \includegraphics[width=1\linewidth]{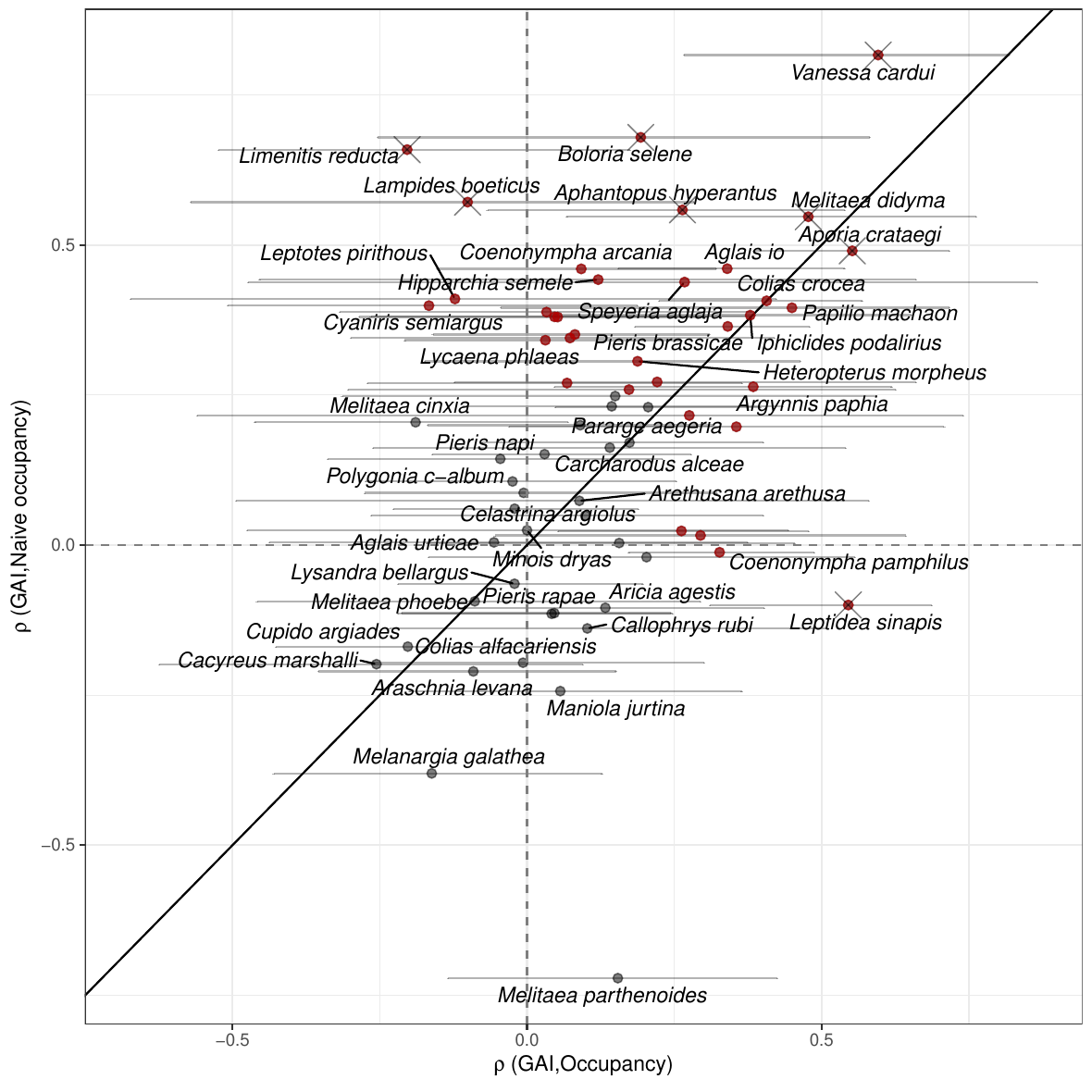}
    \caption{Pearson's correlation between GAI-occupancy and GAI-naïve occupancy. Occupancy was estimated with the  \texttt{tPGocc.RE} model with department random effects. Estimated annual occupancy was the average (point) estimate across the $n=300$ posterior distribution draws of this parameter, which were used to obtain the 95\% credible intervals around the $\rho(\text{GAI},~\text{Occupancy})$ correlations. Red points show species with correlation higher than 0.25 for $\rho(\text{GAI},~\text{Occupancy})$ and/or $\rho(\text{GAI},\text{naïve occupancy})$, and red points with crosses show species with correlation higher than 0.5 for $\rho(\text{GAI},~\text{Occupancy})$ and/or $\rho(\text{GAI},\text{naïve occupancy})$. The solid line represents the perfect 1:1 relationship between the correlations. Vertical and horizontal dashed lines represent the zone of zero correlation.}
    \label{fig:biplot_correlation}
\end{figure}

The average Pearson's correlation coefficient between the $\log(\text{GAI})$ and the estimated occupancy $\rho(\text{GAI},\text{Occupancy})$ was greater than zero for 47 out of the 65 evaluated species (72\%), and the correlation between $\log(\text{GAI})$ and naive occupancy $\rho(\text{GAI},\text{naïve occupancy})$ was above zero for 49 species (75\%). Few species showed intermediate to strong correlation. We found $\rho(\text{GAI},\text{Occupancy})\ge0.25$ for 17 species, and $\rho(\text{GAI},\text{naïve occupancy})\ge0.25$ for 28 species (red points in Fig. \ref{fig:biplot_correlation}). Eleven butterfly species showed $\rho\ge 0.25$ in these two comparisons: \textit{Aglais io}, \textit{Aphantopus hyperantus}, \textit{Aporia crataegi}, \textit{Argynnis paphia}, \textit{Colias crocea}, \textit{Iphiclides podalirius}, \textit{Melitaea didyma}, \textit{Papilio machaon}, \textit{Pieris brassicae}, \textit{Speyeria aglaja}, and \textit{Vanessa cardui} (Fig. \ref{fig:biplot_correlation}). Three species showed $\rho(\text{GAI},\text{Occupancy})\ge0.5$, and six species showed $\rho(\text{GAI},\text{naïve occupancy})\ge0.5$, as depicted by the red points with crosses in Fig. \ref{fig:biplot_correlation}. Only \textit{Vanessa cardui} showed $\rho>0.5$ in both comparisons (Fig. \ref{fig:biplot_correlation}).

\begin{figure}[htbp]
    \centering
    \includegraphics[width=1\linewidth]{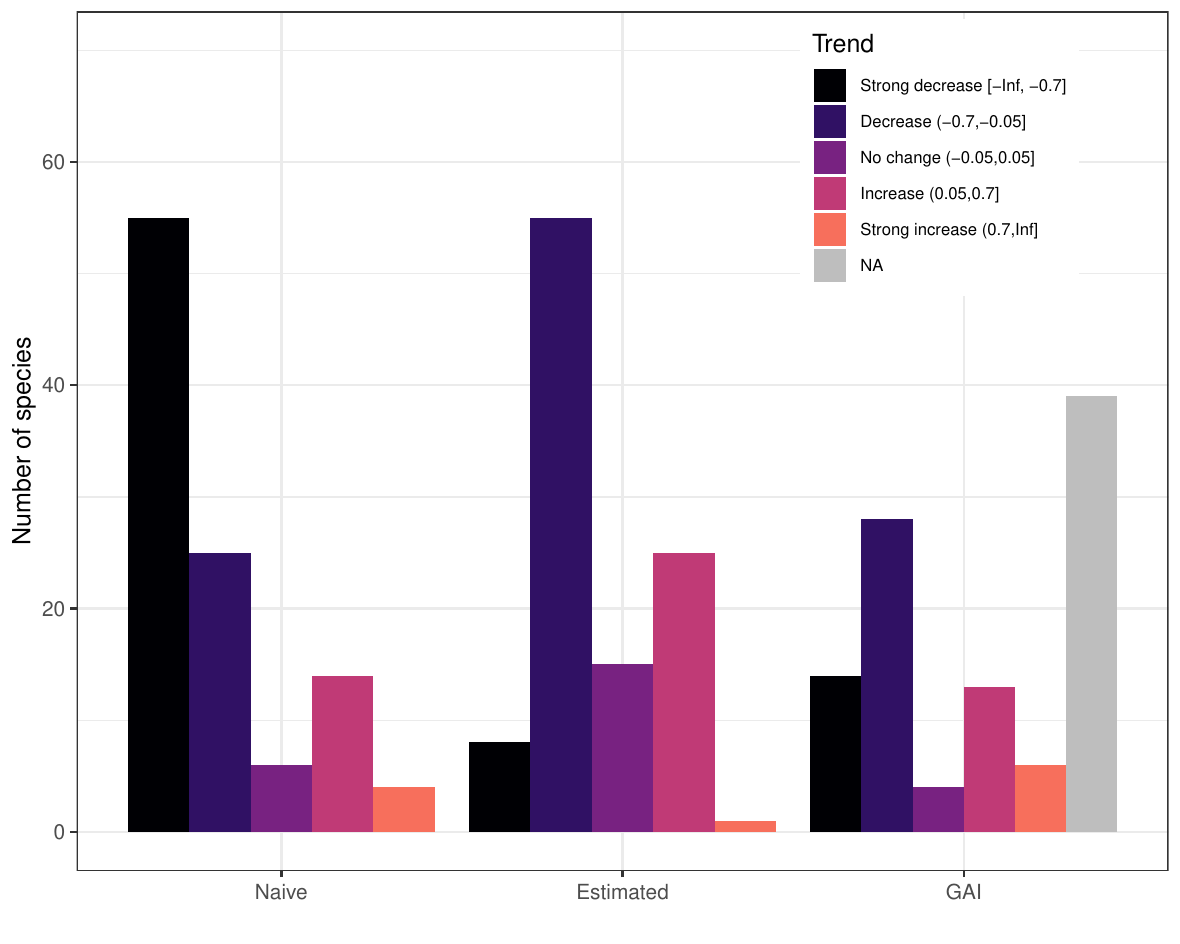}
    \caption{Comparison of the number of butterfly species (y-axis) per trend category (key and bar colors) and metric (x-axis) used to calculate the $\log(\text{GR})$. `NA'  represents the number of species in the occupancy dataset that were absent from the STERF data ($n=29$). `Estimated' represents the average estimated occupancy through the \texttt{tPGocc.RE} model with department random effects.}
    \label{fig:summary_trends}
\end{figure}

The categorization of $\log(\text{GR})$ values of each metric into trends showed that $n=63$ species ($61\%$ out of 104) had $\log(\text{GR})\le -0.05$ considering estimated occupancy, $n=80$ species ($77\%$ out of 104) for the naïve occupancy, and $n=42$ species for the GAI ($65\%$ out of the 65 analysed species). A greater percentage of butterfly species were in the `decrease' category for estimated occupancy ($n=53$ species; $51\%$) and GAI ($n=28$ species; $43\%$) than for naïve occupancy ($n=25$; $24\%$). In contrast, a greater percentage of species showed a trend of `strong decline' for naïve occupancy: $n=55$ ($53\%$), compared with $n=8$ ($8\%$) and $n=14$ ($22\%$) species in `strong decline' considering estimated occupancy and GAI, respectively (Fig. \ref{fig:summary_trends}). 

Estimated occupancy, GAI and the naïve occupancy also differed in terms of the percentage of species with trends of `increase' and `strong increase'. The $\log(\text{GR})$ based on naïve occupancy showed $n=18$ ($17\%$) species in the `increase' category, whereas the $\log(\text{GR})$ based on GAI and estimated occupancy indicated increase for $n=19$ ($29\%$) and $n=25$ ($24\%$) species, respectively (Fig. \ref{fig:summary_trends}). The number of species in the `strong increase' category was lower for $\log(\text{GR})$ based on estimated occupancy ($n=1$; $1\%$) than for naïve occupancy ($n=4$; $4\%$) and GAI ($n=6$; $8\%$).

\subsection{Threshold analysis}

\begin{figure}[htbp]
    \centering
    \includegraphics[width=1\linewidth]{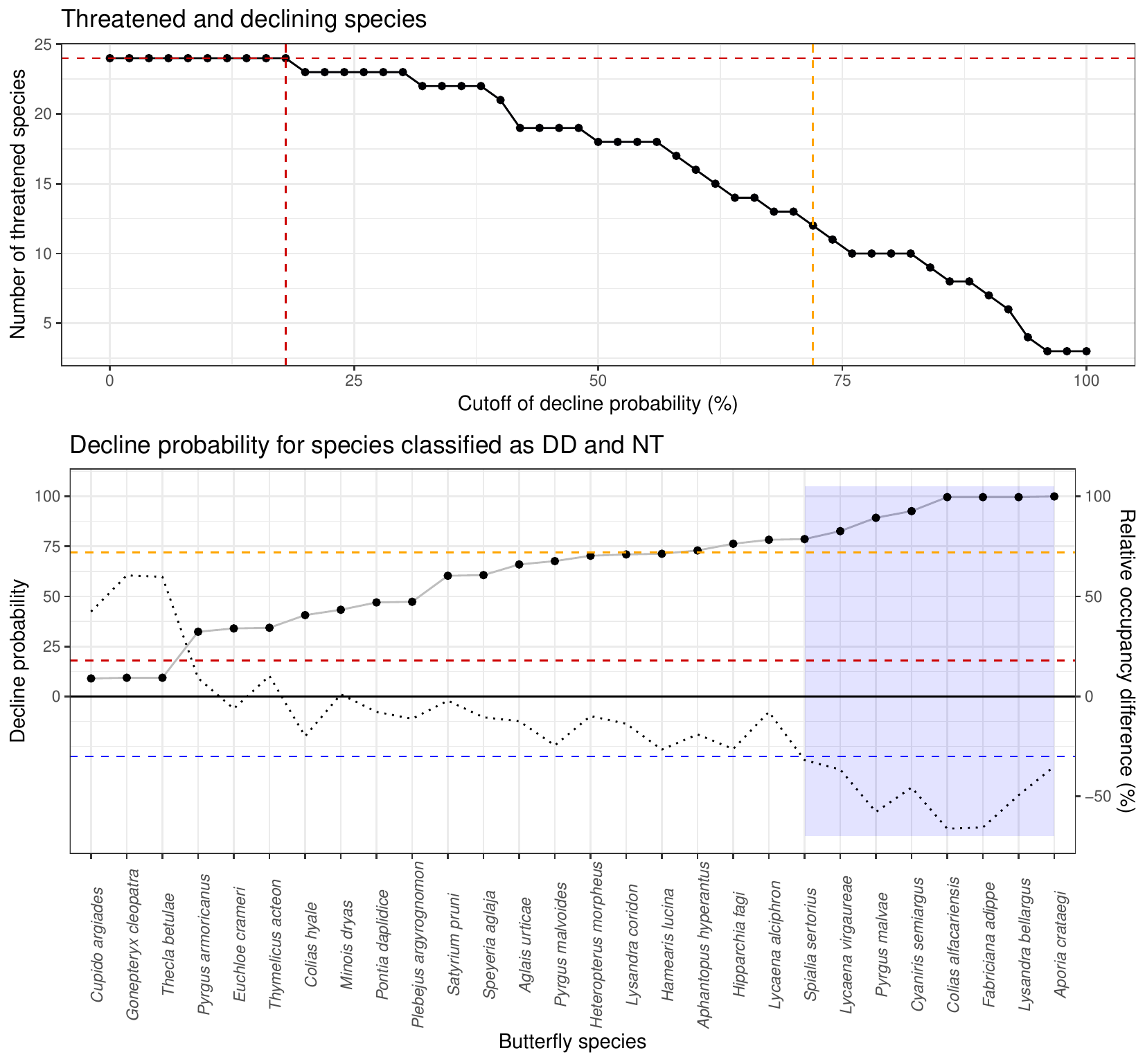}
    \caption{Results of the threshold analysis and classification of butterfly species into threatened species. In the top we show the threshold analysis for threatened species, with all tested cutoffs $p_{\text{decline}}$ shown along the x-axis (percentage scale). The horizontal red dashed line in the top indicates the number of threatened species in the dataset. The optimal cutoff $p_{\text{decline}}^* = 0.18$ needed to classify all threatened species as such is represented by the vertical red dashed line, and the median decline probability of $0.72$ is depicted by the vertical orange dashed line. In the bottom plot, we show the application of $p_{\text{decline}}^* = 18\%$ (horizontal red dashed line) and $p_{\text{decline}}^* = 72\%$ (median decline probability, horizontal orange dashed line) to DD and NT species. The second y-axis in the bottom plot shows the relative occupancy difference between 2005 and 2024. The blue dashed line indicates -30\% relative difference in occupancy, which represents the occupancy decline of Vulnerable species. The blue shading highlights species that show a probability of decline greater than 72\% and a difference in relative occupancy of less than -30\%.}
    \label{fig:threshold-analysis}
\end{figure}

A cutoff of $p_{\text{decline}}^* = 0.18$ (or 18\% decline probability) was optimal to classify all 24 threatened species as such (Fig. \ref{fig:threshold-analysis}). This low cutoff value was caused by \textit{Lopinga achine}, which is listed as Endangered in Aquitaine and Poitou-Charentes and showed a low probability of decline according to the occupancy model. If we apply the $p_{\text{decline}}^* = 0.18$ to the estimated probabilities of decline of the 28 DD-NT species, we would classify 25 of them as 'threatened' (Fig. \ref{fig:threshold-analysis}). 

The median probability of decline among the 24 threatened species was 72\% (Fig.\ref{fig:threshold-analysis}), which was similar to the average decline probability of 70\%. Eight out of 28 DD and NT species would qualify as `threatened' if we apply the 72\% cutoff to their probability of decline and the 30\% occupancy decline (blue shading, Fig. \ref{fig:threshold-analysis}). The selective cutoff of 72\% seems more realistic than the 18\% cutoff, signaling DD and NT species that showed high probability of decline and sharp  relative occupancy declines between 2005 and 2024, such as \textit{Colias alfacariensis}, \textit{Fabriciana adippe}, \textit{Aporia crategi}, and \textit{Lysandra bellargus} (Fig. \ref{fig:threshold-analysis}).

\subsection{Sensitivity analyses}

There were small differences in the number of species declining or increasing with the use of alternative baseline years (Fig. C.1). The main effect of alternative baseline years was that more species showed a consistent increase in occupancy (95\% CI bounds of occupancy differences lying above zero) when more recent baselines were used (Table C.1). 

Considering the occupancy metric, we found that the difference in occupancy and the linear regression trend were strongly correlated across species. The Pearson's correlation coefficient between the difference in occupancy and the linear trend was $\rho=0.79$ (95\% CI = $[0.71, 0.85]$) considering the baseline of 2005, and it was $\rho = 0.77$ in average considering the alternative baseline years (Figs. C.2-C.3). For \textit{Quercusia quercus, Melanargia galathea} and \textit{Pararge aegeria}, both occupancy difference and the linear trends indicated occupancy declines, although consistent declines were only observed for the difference in occupancy (i.e. 95\% CI bounds of absolute difference in occupancy lying below zero). Fewer species were identified as declining based on the difference in occupancy than based on the linear regression trend (Table C.2). Fourteen species with  linear trends' CI below zero had the CI of occupancy difference including the zero. These were: \textit{Plebejus argyrognomon, Nymphalis antiopa, Arethusana arethusa, Pyrgus malvae, Lycaena alciphron, Nymphalis polychloros, Aglais io, Argynnis paphia, Coenonympha oedippus, Cupido minimus, Erynnis tages, Euphydryas aurinia, Heteropterus morpheus} and \textit{Ochlodes sylvanus} (Fig. C.3). No threatened species increased in occupancy when considering both the difference in occupancy and the linear trend (Fig. C.3).

\section{Discussion}

Our analysis showed a greater number of butterfly species presenting trends of decline in occupancy rather than increase over a period of 20 years. The estimated occupancy trends were sensible, and agreed reasonably well with abundance-based trends from standardized survey data. However, there were important discrepancies between the estimated area of occupancy, the decline probability, and the red lists of threatened species. Specifically, we found that: i) the current AOO for both threatened and non-threatened species was larger than IUCN area thresholds, ii) there are DD and NT species that experienced strong occupancy declines over the past two decades. Taken together, these results show a predominance of occupancy declines, although these declines might be imperfectly depicted in red lists.

% 1 - prevalence of losers over winners
\subsection{Losers and winners}
The prevalence of declining over thriving species corroborates a growing corpus of evidence of decline of butterfly populations globally \citep{riva2026addressing, finn2023more} and at national (single or multiple countries) \citep{fox2015state, van2019over, warren2021decline, edwards2025rapid, vanswaay2025grassland, van2025measuring, leuenberger2025three} and regional scales \citep{engelhardt2022consistent}. Sensitivity analyses showed that these results were overall robust to the choice of baseline year and decline metric. Occupancy in the past was higher than current occupancy for 62.5\% ($n=65$) of the butterfly species in Nouvelle-Aquitaine, and linear trends showed that occupancy declined for 70\% ($n=73$) of the species. The association between occupancy differences and linear trends was strong, showing that both metrics are useful for detecting occupancy trends. 
% However, differences in occupancy were preferred here because they were more cautious and indicated a subtly lower number of declining species when compared with the trends from linear regressions, being potentially more useful for identifying species facing genuine threats \textbackslash{}citep\{didham2020interpreting\}.
% I would keep this idea for the discussion as it seems intrinsically questionable to prefer selecting only the extreme years of the time series rather than the whole series and because the arguments are not that solid (maybe some threatened species are increasing and maybe there are more declining species than the ones identified with occupancy)

Our results provide evidence that butterfly species predominantly lost occupancy area in SW France over the last two decades, with an average $5.75\%$ decline in relative occupancy from 2005 to 2024 across all species, and a range from $0.7\%$ to $77.87\%$ relative occupancy decline among the declining species. Among the species that showed the most pronounced declines in occupancy were the alcon blue \textit{Phengaris alcon} and the large copper \textit{Lycaena dispar}, which are species with recognized declines in occupancy and abundance both nationally \citep{agnoux2026contribution} and in the former administrative regions of Aquitaine \citep{oafs2019liste, gourvil2022atlas} and Poitou-Charentes \citep{Poitou2019liste}. We also found trends agreeing with those reported in previous large-scale assessments of butterfly populations in Europe \citep{vanswaay2025grassland, van2025measuring}. For example, certain grassland-specialist butterflies showing sharp declines throughout Europe \citep{vanswaay2025grassland} also showed declines in Nouvelle-Aquitaine, notably the marsh fritillary \textit{Euphydryas aurinia} and species from the blues group such as the adonis blue \textit{Lysandra bellargus}, the mazarine blue \textit{Cyaniris semiargus} and the small blue \textit{Cupido minimus}. Species like the adonis blue and the small blue, and others like \textit{Aglais urticae, Pyrgus malvae} and \textit{Pyrgus malvoides}, are recognized as widely distributed in France \citep{houard2026conservation}, and were recently classified as ``Near-Threatened'' at the European level \citep{van2025measuring}. We found a declining occupancy trend for all these species in Nouvelle-Aquitaine during the last two decades.

We found that nineteen butterfly species showed probabilities of decline of at least 90\% and $\ge30\%$ occupancy reduction over the study period; only four of them are formally listed as threatened in the three former administrative regions of Aquitaine, Poitou-Charentes, and Limousin. Examples of strong decline among non-threatened species (Least Concern, DD, NT) include the black-veined white \textit{Aporia crataegi}, the peacock butterfly \textit{Aglais io}, the comma \textit{Polygonia c-album}, and the adonis blue \textit{Lysandra bellargus}. The black-veined white was considered as Near-Threatened in the former administrative region of Aquitaine \citep{gourvil2022atlas}, with few data sources supporting its decline. A recent comparison of historical and current butterfly data (late 19th century vs. 2010-2011) for the city of Bergerac, Department of Dordogne, showed that the black-veined white was present in the past but it is now locally extinct \citep{simpson2022comparison}. For the others, we found that the peacock butterfly, the comma and the adonis blue, which occupied in average $63\%$, $54\%$ and $32\%$ of the studied cells in 2005, declined to $44\%$, $33\%$ and $14\%$ occupied cells in 2024, depicting sharp reductions of $30\%$, $39\%$, and $56\%$ in their occupancy area over the last two decades in Nouvelle-Aquitaine. Thus, occupancy declines were not limited to species that are known to be threatened, reinforcing the risk that relying solely on pre-existing conservation status lists can cause managers to overlook early-warning declines in common taxa.

The most proximal causes of widespread butterfly range contractions are their strong sensitivity to variation in habitat availability and quality at fine scales -- mainly regarding the loss of suitable habitats and host plants, and high level of pesticides/chemical pollution -- \citep{fox2015state, warren2021decline, edwards2025rapid, leuenberger2025three}, the limited dispersal ability and difficulties to keep track climate changes, which act at broader scales but have a strong effect on the activity and reproduction of butterflies \citep{schmucki2016regionally}. In Nouvelle-Aquitaine, the main causes of the local declines of butterfly populations are the homogenization of the landscape and destruction of preferred habitats (dry and humid grasslands, hay meadows, woodlands, scrubs, heaths and peat bogs), which are rich in host plants and nectar sources. These impacts are compounded by climate change and the intensive pesticide application across region's orchards, vineyards and croplands \citep{gourvil2022atlas}, threats that are projected to persist or escalate in the coming decades \citep{andriamanantena2022climate}. 

% 2 Correspondence between estimated occupancies and abundance indices calculated with independent standardized data
\subsection{Comparison of occupancy with the abundance index}
Occupancy trends were estimated using a merging of datasets dominated by opportunistic data, and therefore spatial and temporal sampling bias could remain an issue even if the models partially correct for it \citep{altwegg2019occupancy, johnston2020estimating, rapacciuolo2021deriving}. To evaluate how sensible were these occupancy estimates, we compared i) estimated occupancy with an index of abundance (GAI) applied to high-quality data from the French butterfly monitoring program, and ii)  $\log(\text{GR})$ based on occupancy and GAI. We found positive GAI-occupancy correlations for 72\% of the species and a similar proportion of species across the different $\log(\text{GR})$ trend categories for GAI and occupancy. We consider these results promising compared with the agreement reported in the literature. For instance, \cite{agnoux2026contribution} found that abundance trends of butterfly species showed similarities between opportunistic garden counts (surveys of gardens amid urbanized areas in north of France) and counts from two standardized schemes (STERF in France, and the Butterfly Monitoring Scheme in UK). They found consistent trends between pairs of schemes for 55-65\% of the species (higher consistency between French schemes), and 40\% of consistency across all three schemes. Similarly, \citet{vanstrien2013opportunistic} found consistent butterfly and dragonfly occupancy trends from models fitted to opportunistic and standardized surveyed data. For butterflies, these authors found that, out of fifteen species showing significant trends from standardized surveyed data, ten showed significant trends in occupancy based on opportunistic data. We found equivalent if not slightly better match. 

\subsection{Comparison of occupancy with IUCN criteria applied at the regional scale}
The threshold analysis revealed that some Data Deficient and Near-Threatened species showed pronounced occupancy declines over the two decades. In our dataset, the 24 threatened species showed a median decline probability of 72\%. Combining the 72\% cutoff with a relative occupancy decline of at least 30\% (A2 criterion of the IUCN) would qualify eight DD and NT species as of conservation concern (blue shading, Fig. \ref{fig:threshold-analysis}), suggesting that current conservation concerns could be underestimated. Also, we found some discrepancies between IUCN threat categories and occupancy trends for threatened species. For instance, no species showed relative occupancy declines above the 80\% IUCN threshold. However, species such as \textit{Phengaris alcon, Boloria selene}, and \textit{Lycaena dispar} showed more pronounced occupancy declines than their status would have suggested. These discrepancies could partly reflect historical declines that occurred before our study period, as well as differences in classification procedures among former administrative regions. For instance, the alcon blue \textit{Phengaris alcon} qualifies as Vulnerable in Aquitaine due to criterion `A' regarding population size assessments \citep{oafs2019liste, gourvil2022atlas}, whereas it qualifies as Critically Endangered in Poitou-Charentes based on geographic range (AOO) contractions (criterion `B2') \citep{Poitou2019liste}. The updated results show that the alcon blue should probably be listed as Endangered at the Nouvelle-Aquitaine level. 

Imperfect detection can cause many apparent absences in data that support distribution assessments and threat assignments to actually correspond to false negatives \citep{zulian2021integrating, bennett2024ignoring}. To remedy this, we estimated the area of occupancy (AOO) with our models and associated 90\% CI for each species, which are consistent with IUCN's `B' criterion used to identify species that are threatened due to their small current areas of occupancy \citep{anderson2023integrating}. While relative occupancy reductions were pronounced for some species, estimated AOO in the last decade remained always larger than the $2,000~\text{km}^2$ threshold area under criterion `B' for classification of species in the Vulnerable category \citep{natural2024iucn}. In turn, the naïve AOO were always smaller than the estimated AOO, and lower than the $2,000~\text{km}^2$ threshold for 45\% of the species. These results show that studied species can be truly more widespread than the raw occupancy data suggest. This asks the question, however, of whether IUCN area criteria are meant to be applied to estimated area of occupancy, as reconstructed with occupancy models, or whether the areas reported are rules of thumb meant to be used with naïve occupancy. Estimated area of occupancy is considered more reliable than the naïve occupancy to determine species distributions \citep{kery2013analysing, bennett2024ignoring}, as it accounts for uncertainty, sampling effort and detectability, and may align more closely with AOO metrics useful for local and regional conservation policies.

% The underestimation of occupancy persists even when coarser resolutions are used. For instance, the Aquitaine Butterfly Atlas \citep{gourvil2022atlas} gathered butterfly data at 10 x 10 km resolution. We aggregated our model results—originally at a 1 × 1 km resolution—to an Atlas-like 10 × 10 km resolution to compare occupancy in the Atlas (Aquitaine) and naïve and estimated occupancies (Nouvelle-Aquitaine). We found that occupancies were similar for widespread species such as \textit{Aglais io, Maniola jurtina}, and \textit{Gonepteryx rhamni}--for which Atlas and estimated occupancies were above 90\% and naïve occupancy above 80\%-- because their detection probability are high. However, occupancies differed more consistently for rarer species such as \textit{Lycaena dispar} and \textit{Phengaris alcon}: \textit{L. dispar} Atlas occupancy was 45.88\%, naïve occupancy was 32\%, and estimated occupancy was 77\%, and \textit{P. alcon} Atlas occupancy was 9.05\%, naïve occupancy was 5\%, and estimated occupancy was 40\%. 
 
That said, we do not blindly rely on the occupancy estimates of all species, because for some the estimated AOO was excessively large, stable and uncertain to be reliable, as for instance for the false grayling \textit{Arethusana arethusa}. Some caution in interpretation is therefore warranted due to the risk of model misspecification and occupancy overestimates, arising from the omission of important occupancy and detection covariates, wrong forms of covariates in the model, the use of wrong link functions or other unmet parametric assumptions. Therefore, a case-by-case evaluation of model suitability is appropriate. Detailed evaluations are also relevant for assessing the factors underlying the increased occupancy from 2005 to the present of certain Near-Threatened species in Aquitaine and Poitou-Charentes, such as \textit{Gonepteryx cleopatra} and \textit{Cupido argiades}, as well as the declining trends observed for the Least Concerned species \textit{Quercusia quercus}, \textit{Celastrina argiolus}, \textit{Aricia agestis} and \textit{Polygonia c-album}, species that are relatively generalist \citep{gourvil2022atlas} and for which we still lack explanations for the declines. Phenological patterns may represent a potential source of uncertainty and bias in occupancy estimates: monthly curves of detection probability obtained from our models reflect both phenology and observer preferences (see associated ShinyApp). Also, one single curve was estimated for all years, which may not adequately capture inter-annual fluctuations in species occupancy and abundance \citep{schmucki2016regionally}. Future work could explore the use of more sophisticated detection models \citep[e.g.][]{matechou2014monitoring, strebel2014studying, schmucki2016regionally, fajgenblat2025backcasting} and their influence on occupancy estimates. %"sophisticated" traduces more effectively that the models can be more flexible but also that these could be overparameterized if not careful... 

% 4 Occupancy models are robust
\subsection{Robustness of occupancy models to data quantity trends and opportunities of application}
In parallel to trend analyses with empirical data, we show through simulations that occupancy models are robust to temporal trends on data quantity, and we provide an update on the robustness assessments of occupancy models made by \cite{kery2010site} and \cite{isaac2014statistics}. Our study compares the latest, up-to-date multi-season occupancy models with random effects, on realistic scenarios of data increases and heterogeneity. Model evaluations showed that the multi-season site occupancy model with temporal autocorrelation and year random effects in the detection submodel was the most robust method to estimate annual occupancy and associated parameters. The \texttt{tPGocc.RE} model provided accurate and precise estimates of parameters underlying the generation of temporally structured random effects, so annual occupancy values estimated with their help were reliable. Another attractive aspects of \texttt{tPGocc.RE} model are computation efficiency and the wider credible intervals around occupancy during initial years. Efficiency matters a lot to analyse big detection/non-detection histories like ours for multiple species, which we did in around one week. However, this model did not account for spatial autocorrelation, and relies on the geographical variation in occupancy captured by site covariates. There is still no good solution for this, because the equivalent occupancy model with spatial autocorrelation does not perform well at large spatial scales in estimating parameters that describe both spatial and temporal autocorrelation \citep{belmont2024spatiotemporal, luza2026evaluating}. Models without the year random effects in the detection submodel were over confident regarding initial occupancy estimation, which might be unrealistic in many instances due to a scarcity of records in the initial years of data \citep{vanstrien2013occupancy, dennis2017efficient}. Credible intervals were more plausible in occupancy models with year random effects, while the average occupancy was well aligned with the true occupancy. Thus, the estimation of a single detection probability for all years is not an optimal solution because it can prevent the model to adequately handle trends in the quantity of data and report fair uncertainty estimates for the baseline year.

Occupancy models can robustly help to fill data gaps and to resolve uncertainties in species threat assessments. The recent review by \cite{warren2021decline} showed a lower number of red-listed species in France than in other countries in Europe such as Belgium and Netherlands. While this scenario may be promising, the scarcity of information on population trends and the uncertainty in existing information may obscure real population trends -- whether declining or increasing -- in France. Moving forward, we see the possibility of applying occupancy models to similar data covering all of metropolitan France, or other countries in Europe with similar data, which is possible given the pace at which opportunistic data are obtained, uploaded and stored in online data bases, and the interest on the part of decision makers in obtaining rapid and up-to-date summaries of population status \citep{outhwaite2019annual, boyd2023operational, vimont2025routine}. 

% concluding remarks -- Fred thought it was already said many times and the previous paragraph consituted an actually much stronger, pragamatic ending. 
%\section{Conclusions}
%Our findings show that biases present in opportunistic data do not constitute an insurmountable barrier for modeling trends and producing timely and scalable population metrics, provided that the sources of heterogeneity are addressed through occupancy models \citep{vanstrien2013opportunistic,  altwegg2019occupancy, johnston2020estimating, vonhirschheydt2023mixed, doser2024fractional}. The application of occupancy models allowed to generate data to test the correspondence between estimated occupancy trends and species' abundance trends and threat status, providing an opportunity to critically evaluate existing information about butterfly population trends based on naïve occupancy and data from standardized survey protocols alone. Finally, in terms of trends, we found that loser species actually prevailed over the winners in SW France, an unfortunate symptom of increasing human impacts on biodiversity and natural resources. Promotion of natural reserves, improvement and restoration of suitable habitats (e.g. more host plants, perhaps with focus on butterflies of conservation concern) and restoration of connectivity between sites \citep{warren2021decline} remain crucial for curbing the negative trends observed in butterfly populations.  

\section{Acknowledgments}
This work was supported by the cooperation No OFB-22-1513 between INRAE (French Agricultural and Environmental Institute) and OFB (French Office of Biodiversity, OFB). FB acknowledges support from Bordeaux Métropole. All authors acknowledge the support from the Nouvelle-Aquitaine Wildlife Observatory (FAUNA). We thank Fabien Laroche, Fr\'ed\'eric Gosselin and Lise Maciejewski for contributing during discussions. A list of contributors to the whole dataset can be found in the FAUNA website: \url{https://observatoire-fauna.fr/programmes/portails-taxonomiques/papillons-de-jour}. The raw names/IDs of contributors of data used in the present study can be found in our GitHub page - Online Supporting Information D. We warmly thank all the individuals and institutions who contributed data. We thank R. Schmucki for sharing the eBMS data with us, and Benoit Fontaine and Mathieu Deflores (MNHN) for coordinating the eBMS/STERF program in France.

\section{Data Availability Statement}
Code used in simulations and empirical data analyses, as well the supporting information, are available on GitHub \url{https://github.com/andreluza/butterfly_trends_v1.git}. The released dataset contains data for the 80 non-sensitive species. Habitat covariates (CESBIO) and elevation (EU-DEM) were downloaded from \url{https://www.cesbio.cnrs.fr/donnees/} and \url{https://sdi.eea.europa.eu/catalogue/srv/api/records/3473589f-0854-4601-919e-2e7dd172ff50}, respectively. The spatial grids of $1 \times 1$ km (used in occupancy estimation), $2 \times 2$ km (used in comparisons with IUCN) and $10 \times 10$ km resolution (used in the maps shown in the ShinyApp) were downloaded from: \url{https://observatoire-fauna.fr/ressources/publications?typePublication%5B%5D=fauna&themesID%5B%5D=6}. Atlas data mentioned in the Discussion \citep{gourvil2022atlas} were obtained from the FAUNA Website: https://observatoire-fauna.fr/programmes/portails-taxonomiques/papillons-de-jour/atlas. The ShinyApp showing extended results is available on \url{https://andreluza.shinyapps.io/trends_app/}.
 
\bibliography{occupancy_trends.bib}
\bibliographystyle{sn-basic.bst}

\end{document}